\documentclass[a4paper]{article}
\usepackage{geometry}
\usepackage{amsmath}
\usepackage{amssymb}
\usepackage{indentfirst}
\usepackage{mathdots}
\usepackage{cite}
\usepackage[colorlinks, linkcolor=blue, citecolor=blue]{hyperref}
\usepackage{xcolor}
\usepackage{mathrsfs}
\usepackage{booktabs}
\usepackage{enumitem}
\usepackage{authblk}
\usepackage{afterpage}
\usepackage{amsfonts,ntheorem}
\usepackage{threeparttable}
\usepackage{bm}
\usepackage{subfigure, epsfig}
\usepackage{setspace}
\usepackage{makecell}
\numberwithin{equation}{section}

\usepackage{algorithm}
\usepackage{algpseudocode}
\usepackage{comment}
\usepackage{cases}

\makeatletter

\newcommand{\Rmnum}[1]{\expandafter\@slowromancap\romannumeral #1@}
\makeatother

\newcommand\rank{\operatorname{rank}}
\newtheorem{theorem}{Theorem}[section]
\newtheorem{lemma}[theorem]{Lemma}
\newtheorem{corollary}[theorem]{Corollary}
\newtheorem{proposition}[theorem]{Proposition}

{ 
\theoremstyle{plain}
\theorembodyfont{\normalfont} 

\newtheorem{definition}[theorem]{Definition}
\newtheorem{example}[theorem]{Example}
\newtheorem{remark}[theorem]{Remark}
}

\newenvironment{proof}{\noindent{\textbf{\emph{Proof.}}}}

\allowdisplaybreaks[4]

\definecolor{mydarkgreen}{RGB}{0,100,0}
\begin{document}

\title{\Large Purity and Impurity of Quantum $(r,\delta)$-LRCs from Nested Matrix-Product Codes}
\author[1]{{\small{Kun Zhou}} \thanks{E-mail address: \texttt{kzhou@bimsa.cn}}}
\author[1]{{\small{Meng Cao}} \thanks{E-mail address: \texttt{mengcaomath@126.com} (corresponding author)}}
\affil[1]{\footnotesize{Beijing Institute of Mathematical Sciences and Applications (BIMSA), Beijing, 101408, China} }
\renewcommand*{\Affilfont}{\small\it}

\date{}
\maketitle

{\linespread{1.4}{

\vskip -7mm

\noindent {\small{{\bfseries{Abstract:}} This paper studies the purity and impurity of quantum $(r,\delta)$-locally repairable codes (LRCs) that are constructed from optimal $(r,\delta)$-LRCs arising from nested matrix-product (MP) codes. Unlike previous work, we focus on the pure and impure phenomena arising from the intrinsic structure of nested MP codes. We discover a distinctive purity phenomenon for these codes. Roughly speaking, when the MP code $\mathcal{C}(A)$ is a Hermitian (resp. Euclidean) dual-containing optimal $(r,\delta)$-LRC obtained from nested MP codes with minimum distance $d(\mathcal{C}(A)) = 2\delta$, it always induces a pure quantum $(r,\delta)$-LRC. This property does not hold for general optimal $(r,\delta)$-LRCs. The main technical tool in this paper is a structural theorem for general optimal $(r,\delta)$-LRCs with $d=\delta$. Since optimal $(r,\delta)$-LRCs from nested MP codes always contain constituent codes with $d=\delta$, our results demonstrate that this structural theorem is the main reason behind our different purity criteria and impurity criteria for nested MP codes.

\vspace{6pt}


\vspace{6pt}
}

\section{Introduction}\label{sec:intro}
Classical locally repairable codes (LRCs) are essential for efficient data recovery in large-scale distributed storage systems. Their theoretical foundation was laid by Gopalan et al.~\cite{Gopalan2012} and later extended by Prakash et al.~\cite{Prakash2012}, who introduced the generalized Singleton-like bound
\begin{equation}
d \le n-k+1-\bigl(\lceil k/r\rceil-1\bigr)(\delta-1).
\label{eq:singleton-LRC}
\end{equation}
Codes that attain this bound are called \emph{optimal} $(r,\delta)$-LRCs.

The quantum counterpart of classical LRCs was introduced by Golowich and Guruswami~\cite{Golowich2025} and by Galindo et al.~\cite{Galindo2024}, opening a new research direction in quantum error correction. Such codes are typically constructed from classical codes via the CSS or Hermitian constructions. Early research mainly focused on \emph{pure} quantum $(r,\delta)$-LRCs that attain the quantum Singleton-like bound in \cite{Galindo2024}, using various classical codes such as MP codes~\cite{Galindo2023}.

Recently, \emph{impure} quantum $(r,\delta)$-LRCs have begun to attract attention (see, e.g.,~\cite{Galindo2026}). These codes behave quite differently and may violate bounds that are valid in the pure setting~\cite{Galindo2026}. Matrix-product (MP) codes are a useful tool for constructing long codes with flexible parameters. Although previous work has explored quantum $(r,\delta)$-LRCs derived from MP codes, all such studies have considered only the pure case~\cite{Galindo2023,CaoZhou2025-mp}. In this paper we study both purity and impurity for quantum $(r,\delta)$-LRCs derived from a particular class of MP codes, namely the nested MP codes, and we try to identify the phenomena that come from the matrix-product structure itself.

Let $\mathcal{C}(A)=[\mathcal{C}_1,\ldots,\mathcal{C}_N]\cdot A$ be a nested MP code whose constituent codes are optimal $(r,\delta)$-LRCs, and suppose that $\mathcal{C}(A)$ itself is an optimal $(r,\delta)$-LRC which is Euclidean dual-containing (resp. Hermitian dual-containing).
Here, $\mathcal{C}(A)$ is called a nested MP code if $\mathcal{C}_1\supseteq \ldots\supseteq \mathcal{C}_{N}$.
Our results show that $\mathcal{C}(A)$ can induce an impure quantum $(r,\delta)$-LRC only when $\delta < d(\mathcal{C}(A)) < 2\delta$. Within this range we provide a general framework for constructing such impure codes, and we give two explicit infinite families.

More precisely, we prove the following results.
\begin{theorem} (see also Theorem \ref{least-pure-x1})
Suppose $\mathcal{C}$ is an optimal $(r,\delta)$-LRC with minimum distance $\delta$ that is Euclidean or Hermitian dual-containing. Then $\mathcal{C}$ induces a pure quantum $(r,\delta)$-LRC.
\end{theorem}

\begin{theorem}(see also Theorem \ref{thm-pure-xx12})
Let $\mathcal{C}(A):=[\mathcal{C}_1,\ldots,\mathcal{C}_{N}]\cdot A$ be a nested MP code, where $A$ is an $N\times N$ invertible matrix over $\mathbb{F}_{q^2}$ (resp. $\mathbb{F}_{q}$). Suppose each $\mathcal{C}_i$ is an optimal classical $(r,\delta)$-LRC and the MP code $\mathcal{C}(A)$ is an optimal classical $(r,\delta)$-LRC that is Hermitian dual-containing (resp. Euclidean dual-containing). If $d(\mathcal{C}(A))=2\delta$, then $\mathcal{C}(A)$ induces a pure quantum $(r,\delta)$-LRC.
\end{theorem}

We also give an example showing that the analogous statement fails for general optimal $(r,\delta)$-LRCs with $d=2\delta$.
We further establish the following criterion for impure quantum $(r,\delta)$-LRCs obtained from nested MP codes.

\begin{theorem}(see also Theorem \ref{thm-impure-x11})
Let $\mathcal{C}(A):=[\mathcal{C}_1,\ldots,\mathcal{C}_{N}]\cdot A$ be a nested MP code, where $A$ is an $N\times N$ invertible matrix over $\mathbb{F}_{q^2}$ (resp. $\mathbb{F}_{q}$). Assume that
\begin{itemize}
\item[(1)] $\mathcal{C}_1$ is a union of disjoint local protection codes and $\lceil\dim(\mathcal{C}_1)/r\rceil\geq 2$;
\item[(2)] $\mathcal{C}(A)$ is a Hermitian dual-containing(resp. Euclidean dual-containing) optimal $(r,\delta)$-LRC;
\item[(3)] $\delta < d(\mathcal{C}(A)) < 2\delta$.
\end{itemize}
Then $\mathcal{C}(A)$ induces an impure quantum $(r,\delta)$-LRC if and only if $\mathcal{C}_{N}$ is Euclidean dual degenerate (resp. Hermitian dual degenerate). In this case, the induced quantum $(r,\delta)$-LRC has parameters
\begin{align}
[[Nn,2(N-1)k_1+2k_N-Nn, 2\delta]]_{q}.
\end{align}
\end{theorem}
Building on this theorem, we also give an explicit construction of impure quantum $(r,\delta)$-LRCs via nested MP codes (Theorem \ref{thm-impure-con}).

Moreover, we explicitly construct two infinite families of impure quantum $(r,\delta)$-LRCs (see Theorems \ref{impure-nest-inf1} and \ref{impure-nest-inf2}), and we also provide additional purity criteria for nested MP codes (see Corollaries \ref{coro-purity-x1} and \ref{coro-purity-x2}).

The paper is organized as follows. Section~2 collects preliminaries on MP codes, optimal $(r,\delta)$-LRCs, quantum $(r,\delta)$-LRCs, optimal $(r,\delta)$-LRCs from nested MP codes, and the decomposition theorem for optimal $(r,\delta)$-LRCs. Section~3 proves a structural theorem for general optimal $(r,\delta)$-LRCs with $d=\delta$ and shows that such codes always induce pure quantum $(r,\delta)$-LRCs. Section~4 presents three purity criteria for nested MP codes. Section~5 establishes an impurity criterion for a class of nested MP codes and uses it to build a framework for constructing impure quantum $(r,\delta)$-LRCs from nested MP codes. Then, we apply the CSS and Hermitian constructions to obtain two infinite families of such codes.

\section{Preliminaries}
\subsection{Notation and Terminology}
\begin{itemize}
\item Let $\mathbb{F}_{q}^{N\times M}$ (resp. $\mathbb{F}_{q^{2}}^{N\times M}$) denote the set of all $N\times M$ matrices over $\mathbb{F}_{q}$ (resp. $\mathbb{F}_{q^{2}}$).

\item For a matrix $A=(a_{i,j})$, its transpose is $A^{\top}:=(a_{j,i})$.

\item For a matrix $A=(a_{i,j})$ over $\mathbb{F}_{q^{2}}$, its conjugate transpose is $A^{\dag}:=(a_{j,i}^{q})$.

\item $\mathbb{N}=\{0,1,2,\ldots\}$ denotes the set of natural numbers, and $\mathbb{N}^+=\mathbb{N} \setminus \{0\}$ the set of positive integers.

\item For $n\in \mathbb{N}^+$, define $[n]:=\{1,2,\ldots,n\}$.

\item For a finite set $S$, $|S|$ denotes its cardinality.

\item For a square matrix $A$, $|A|$ denotes its determinant.

\item Let $A$ be an $N\times N$ matrix, and let $1\leq u_{i}\neq u_{j}\leq N$ and $1\leq v_{i}\neq v_{j}\leq N$ for all $1\leq i\neq j\leq s\leq N$. Denote by
$\left|\begin{pmatrix}
u_{1},&u_{2},&\cdots,&u_{s}\\
v_{1},&v_{2},&\cdots,&v_{s}
\end{pmatrix}_{A}\right|$ the determinant of the submatrix formed by rows $u_{1}',\ldots,u_{s}'$ and columns $v_{1}',\ldots,v_{s}'$, where $1\leq u_{1}'<\ldots< u_{s}'\leq N$, $1\leq v_{1}'<\ldots< v_{s}'\leq N$, $\{u_{1}',\ldots,u_{s}'\}=\{u_{1},\ldots,u_{s}\}$, and $\{v_{1}',\ldots,v_{s}'\}=\{v_{1},\ldots,v_{s}\}$.

\item ${\rm Sym}_{N}$ denotes the symmetric group of permutations on $[N]$.

\item An $N\times N$ matrix $A$ is called a \emph{$\tau$-monomial matrix} if it decomposes as $A=DP_{\tau}$, where $D$ is an invertible diagonal matrix and $P_{\tau}$ is the permutation matrix associated with $\tau\in\mathrm{Sym}_{N}$ (the $\tau(i)$-th row of $P_{\tau}$ is the $i$-th row of the identity matrix $I_{N}$).

\item An $N\times N$ matrix $A=(a_{i,j})$ is \emph{lower triangular} if $a_{i,j}=0$ for all $1\leq i<j\leq N$. If in addition $a_{i,i}=1$ for all $i$, it is called \emph{unit lower triangular}.

\item For a matrix-product code $\mathcal{C}(A):=[\mathcal{C}_{1},\ldots,\mathcal{C}_{N}]\cdot A$,we always assume $N\geq 2$ in the following.
\end{itemize}

\subsection{Duality Relations for Linear Codes}
Let $\mathbb{F}_{q}$ (resp. $\mathbb{F}_{q^{2}}$) be the finite field with $q$ (resp. $q^{2}$) elements, where $q$ is a prime power. An $[n,k,d]_{q}$ (resp. $[n,k,d]_{q^{2}}$) linear code is a $k$-dimensional subspace of $\mathbb{F}_{q}^{n}$ (resp. $\mathbb{F}_{q^{2}}^{n}$) with minimum Hamming distance $d$. These parameters satisfy the \emph{Singleton bound}: $d\leq n-k+1$. A code attaining equality is called a \emph{maximum distance separable (MDS) code}.

For a linear code $\mathcal{C}$ of length $n$ over $\mathbb{F}_{q^{2}}$, its \emph{Euclidean dual} $\mathcal{C}^{\perp_{\mathrm{E}}}$ and \emph{Hermitian dual} $\mathcal{C}^{\perp_{\mathrm{H}}}$ are defined by
\begin{align*}
\mathcal{C}^{\perp_{\mathrm{E}}}&=\Big\{\mathbf{x}\in\mathbb{F}_{q^{2}}^{n}:\ \langle\mathbf{x},\mathbf{y}\rangle_{\mathrm{E}}=\sum_{i=1}^n x_i y_i=0 \ \text{for all} \ \mathbf{y}\in \mathcal{C}\Big\}, \\
\mathcal{C}^{\perp_{\mathrm{H}}}&=\Big\{\mathbf{x}\in\mathbb{F}_{q^{2}}^{n}:\ \langle\mathbf{x},\mathbf{y}\rangle_{\mathrm{H}}=\sum_{i=1}^n x_i y_i^{q}=0 \ \text{for all} \ \mathbf{y}\in \mathcal{C}\Big\}.
\end{align*}
A linear code $\mathcal{C}$ is called \emph{Hermitian dual-containing} if $\mathcal{C}^{\bot_{\mathrm{H}}}\subseteq \mathcal{C}$, and \emph{Euclidean dual-containing} if $\mathcal{C}^{\bot_{\mathrm{E}}}\subseteq \mathcal{C}$.

\subsection{Matrix-Product Codes and Related Matrices}
Let $\mathcal{C}_{1},\ldots,\mathcal{C}_{N}$ be linear codes of length $n$ over $\mathbb{F}_{q}$, and let $A=(a_{i,j})\in\mathbb{F}_{q}^{N\times M}$ with $N\leq M$. The \emph{matrix-product code} (MP code) $\mathcal{C}(A):=[\mathcal{C}_{1},\ldots,\mathcal{C}_{N}]\cdot A$ consists of all matrix products $[\mathbf{c}_{1},\ldots,\mathbf{c}_{N}]\cdot A$ with $\mathbf{c}_{i}\in\mathcal{C}_{i}$ for $i\in[N]$. The matrix $A$ is called the \emph{defining matrix}, and $\mathcal{C}_{1},\ldots,\mathcal{C}_{N}$ are called the \emph{constituent codes} of $\mathcal{C}(A)$.

Every codeword $\mathbf{c}$ of $\mathcal{C}(A)$ can be written as
$\mathbf{c}=\big(\sum_{i=1}^N a_{i,1}\mathbf{c}_{i},\sum_{i=1}^N a_{i,2}\mathbf{c}_{i},\ldots,\sum_{i=1}^N a_{i,M}\mathbf{c}_{i}\big)$. As shown in~\cite[Page 480]{Blackmore2001Matrix}, if $G_{i}$ is a generator matrix of $\mathcal{C}_{i}$, then $\mathcal{C}(A)$ has the generator matrix
\begin{align}\label{generatormatrix}
G:=\left(
\begin{array}{cccc}
a_{1,1}G_{1}& a_{1,2}G_{1}&  \cdots &a_{1,M}G_{1}\\
a_{2,1}G_{2}& a_{2,2}G_{2}& \cdots &a_{2,M}G_{2}\\
\vdots&\vdots&\ddots&\vdots\\
a_{N,1}G_{N}& a_{N,2}G_{N}& \cdots &a_{N,M}G_{N}  \\
\end{array}\right).
\end{align}

The following lemmas consider the parameters of MP codes.

\begin{lemma}[\cite{Ozbudak2002Note}]\label{proposition1}
Let $\mathcal{C}_{i}$ be an $[n,t_{i},d_{i}]_{q}$ linear code for $i\in[N]$, and let $A\in \mathbb{F}_{q}^{N\times M}$ have full row rank. Then the MP code $\mathcal{C}(A):=[\mathcal{C}_{1},\ldots,\mathcal{C}_{N}]\cdot A$ is a linear code with parameters
$\big[Mn,\sum_{i=1}^{N}t_{i},d(\mathcal{C}(A))\geq \min\{D_{i}(A)d_{i}:i\in[N]\}\big]_{q}$,
where $D_{i}(A)$ denotes the minimum distance of the linear code generated by the first $i$ rows of $A$.
\end{lemma}

\begin{lemma}[\cite{Hernando2009Construction}]\label{nested-distance}
With the notation of Lemma~\ref{proposition1}, if $\mathcal{C}_{1},\ldots ,\mathcal{C}_{N}$ are nested, i.e., $\mathcal{C}_1\supseteq \ldots\supseteq \mathcal{C}_{N}$, then $d(\mathcal{C}(A))=\min\{D_{i}(A)d_{i}:i\in[N]\}$.
\end{lemma}
The following result presents the dual of MP codes.
\begin{proposition}[\cite{Zhang2015Quantum}]\label{proposition4-x1}
Let $\mathcal{C}_{i}$ be a linear code of length $n$ over $\mathbb{F}_{q^{2}}$ for $1\leq i\leq k$, and let $A\in\mathbb{F}_{q^{2}}^{k\times k}$ be invertible.
Then the Hermitian dual of $\mathcal{C}(A)=[\mathcal{C}_{1},\mathcal{C}_{2},\ldots,\mathcal{C}_{k}]\cdot A$ is
$\mathcal{C}(A)^{\bot_{\mathrm{H}}}=\big[\mathcal{C}_{1}^{\bot_{\mathrm{H}}},\mathcal{C}_{2}^{\bot_{\mathrm{H}}},\ldots, \mathcal{C}_{k}^{\bot_{\mathrm{H}}}\big]\cdot (A^{-1})^{\dag}$.
\end{proposition}

Next, we recall the following facts which are implied in \cite[Theorem 2]{CaoZhou2025} concerning an invertible matrix.
\begin{lemma}\label{theorem13}
Let $q$ be an odd prime power and let $\tau\in{\rm Sym}_{N}$. Then the following statements hold:
\begin{itemize}
\item[(1)] If $A\in\mathbb{F}_{q}^{N\times N}$ is invertible, then there exists a unit lower triangular matrix $L\in\mathbb{F}_{q}^{N\times N}$ such that
$LAA^{\top}L^{\top}$ is $\tau$-monomial if and only if
\begin{align}\label{eq-t1}
\tau(1)=\min\left\{s\in [N]: n_{1,s}\neq 0\right\},
\end{align}
where $n_{1,s}$ is the $(1,s)$-entry of $AA^{\top}$, and for every $2\leq i\leq N$,
\begin{align}\label{eq-t2}
\tau(i)=\min\left\{s \in[N]: s\notin\{\tau(1),\ldots,\tau(i-1)\},\
\left|(AA^{\top})\begin{pmatrix}
1,\ldots,i-1,i\\
\tau(1),\ldots,\tau(i-1),s
\end{pmatrix}\right|\neq 0\right\}.
\end{align}

\item[(2)] If $A\in\mathbb{F}_{q^{2}}^{N\times N}$ is invertible, then there exists a unit lower triangular matrix $L\in\mathbb{F}_{q^{2}}^{N\times N}$ such that
$LAA^{\dag}L^{\dag}$ is $\tau$-monomial if and only if
\begin{align}\label{eq-t11}
\tau(1)=\min\left\{s\in [N]: n_{1,s}\neq 0\right\},
\end{align}
where $n_{1,s}$ is the $(1,s)$-entry of $AA^{\dag}$, and for every $2\leq i\leq N$,
\begin{align}\label{eq-t12}
\tau(i)=\min\left\{s \in[N]: s\notin\{\tau(1),\ldots,\tau(i-1)\},\
\left|(AA^{\dag})\begin{pmatrix}
1,\ldots,i-1,i\\
\tau(1),\ldots,\tau(i-1),s
\end{pmatrix}\right|\neq 0\right\}.
\end{align}
\end{itemize}
\end{lemma}

\subsection{Classical $(r,\delta)$-LRCs}\label{LRC}
For an $[n, k, d]_q$ linear code $\mathcal{C}$, we say that the $i$-th symbol $c_i$ ($i\in[n]$) has \emph{$(r,\delta)$-locality} if there exist a subset $S_i\subseteq [n]$ containing $i$ and a punctured code $\mathcal{C}|_{S_i}$ such that $|S_i|\leq r+\delta-1$ and $d(\mathcal{C}|_{S_i})\geq \delta$. Here $\mathcal{C}|_{S_i}$ denotes the code obtained from $\mathcal{C}$ by puncturing the coordinates in $[n]\backslash S_i$. We call $\mathcal{C}$ a \emph{classical $(r,\delta)$-LRC} if every symbol has $(r,\delta)$-locality.

In~\cite{Prakash2012}, the following Singleton-like bound was established for a classical $(r,\delta)$-LRC with parameters $[n,k,d]_q$:
\begin{align}\label{rdelta-singleton}
d\leq n-k+1-\bigg(\bigg\lceil \frac{k}{r}\bigg\rceil-1\bigg)(\delta-1).
\end{align}
A code attaining this bound with equality is called an \emph{optimal $(r,\delta)$-LRC}.

\subsection{Quantum $(r, \delta)$-LRCs}
We use $[[n,k,d]]_{q}$ to denote a $q$-ary quantum code of length $n$, dimension $q^{k}$, and minimum distance $d$. Such a code is a $q^{k}$-dimensional subspace of $(\mathbb{C}^{q})^{\otimes n} \cong \mathbb{C}^{q^{n}}$, capable of detecting up to $d-1$ quantum errors and correcting up to $\left\lfloor \frac{d-1}{2} \right\rfloor$ errors.

The CSS construction, named after Calderbank and Shor \cite{Calderbank1996Good} and Steane \cite{Steane1996Simple}, provides an efficient method for obtaining quantum codes from a pair of linear codes.

\begin{proposition}{\rm (\!\!\cite{Calderbank1996Good,Steane1996Simple}, CSS Construction)} \label{css}
Let $\mathcal{C}_{i}$ be an $[n,k_{i},d_{i}]_{q}$ linear code for $i=1,2$ such that $\mathcal{C}_{2}^{\bot_{\mathrm{E}}}\subseteq\mathcal{C}_{1}$.
Then, there exists an $[[n,k_{1}+k_{2}-n,d]]_{q}$ quantum code, where
\begin{align}\label{distanceee}
d&=\begin{cases}
\mathrm{min}\{d_1,d_2\}, & \mathrm{if}\ \mathcal{C}_{2}^{\bot_{\mathrm{E}}}=\mathcal{C}_{1},\\
\mathrm{min}\{\mathrm{wt}(\mathcal{C}_{1}\backslash\mathcal{C}_{2}^{\bot_{\mathrm{E}}}),\mathrm{wt}(\mathcal{C}_{2}\backslash\mathcal{C}_{1}^{\bot_{\mathrm{E}}})\}, & \mathrm{if}\ \mathcal{C}_{2}^{\bot_{\mathrm{E}}}\neq\mathcal{C}_{1}.
\end{cases}
\end{align}
\end{proposition}

The following proposition, known as the Hermitian construction, offers an effective method for producing a quantum code from a Hermitian dual-containing code.

\begin{proposition}{\rm (\!\!\cite{Ashikhmin2001Nonbinary}, Hermitian construction)}\label{proposition6}
Let $\mathcal{C}$ be an $[n,k,d]_{q^{2}}$ Hermitian dual-containing code. Then, there exists an $[[n,2k-n,d_\text{H}]]_{q}$ quantum code, where
\begin{align}\label{distanceee2}
d_\text{H}&=\begin{cases}
d, & \mathrm{if}\ \mathcal{C}^{\bot_{\mathrm{H}}}=\mathcal{C},\\
\mathrm{wt}(\mathcal{C}\backslash\mathcal{C}^{\bot_{\mathrm{H}}}), & \mathrm{if}\ \mathcal{C}^{\bot_{\mathrm{H}}}\neq\mathcal{C}.
\end{cases}
\end{align}
\end{proposition}

Galindo et al. \cite{Galindo2024} established a fundamental connection between classical codes satisfying dual-containing properties and quantum $(r,\delta)$-LRCs, leading to the following definition.

\begin{definition}[\cite{Galindo2024}]\label{quan-LRC}
Let $\mathcal{C}\subseteq \mathbb{F}_{q^2}^n$ (resp. $\mathcal{C}\subseteq \mathbb{F}_{q}^n$) be a linear code. Assume $\mathcal{C}$ is Hermitian (resp. Euclidean) dual-containing, $\dim(\mathcal{C})=\frac{n+k}{2}$, and $\mathcal{C}$ is a classical $(r,\delta)$-LRC. If the induced quantum code is pure with parameters $[[n,k,d(\mathcal{C})]]_{q}$ and satisfies
\begin{align}
k+2d(\mathcal{C})+2\bigg(\bigg\lceil\frac{n+k}{2r}\bigg\rceil-1\bigg)(\delta-1)=n+2,\label{quan-inqu}
\end{align}
then it is called an \emph{optimal pure quantum $(r,\delta)$-LRC}.
\end{definition}

For an $m\times n$ matrix $H = (\mathbf{h}_1, \mathbf{h}_2, \ldots , \mathbf{h}_n)$, its \emph{support} is defined as $\text{Supp}(H) :=\{i \in [n]:\; \mathbf{h}_i \neq \mathbf{0}\}$.

\begin{lemma}[\cite{Luo2023Three}]\label{local}
Let $\mathcal{C}$ be an $[n, k, d]_q$ linear code, and $r,\delta$ positive integers with $\delta > 1$. The $\alpha$th symbol of $\mathcal{C}$ has $(r,\delta)$-locality iff there exists an $m\times n$ matrix $H$ over $\mathbb{F}_q$ such that:
\begin{itemize}
\item[(1)] $\alpha\in\text{Supp}(H)$;
\item[(2)] $|\text{Supp}(H)|\leq  r +\delta-1$ and any $\delta-1$ nonzero columns of $H$ are linearly independent;
\item[(3)] $H\mathbf{c}^{\top} = \mathbf{0}$ for every $\mathbf{c}\in \mathcal{C}$.
\end{itemize}
\end{lemma}

\subsection{Optimal $(r,\delta)$-LRCs from Nested MP Codes}\label{sectionIII}
We recall a result from~\cite{CaoZhou2025-mp}.

\begin{theorem}\label{thm-comp}
Let $\mathcal{C}(A):=[\mathcal{C}_1,\ldots,\mathcal{C}_{N}]\cdot A$, where $A$ is an $N\times N$ invertible matrix over $\mathbb{F}_{q^2}$ (resp. $\mathbb{F}_{q}$), each $\mathcal{C}_i$ is an optimal classical $(r,\delta)$-LRC with parameters $[n,k_i,d_i]_{q^{2}}$ (resp. $[n,k_i,d_i]_{q}$), and $\mathcal{C}_1\supseteq \ldots\supseteq \mathcal{C}_{N}$. Then $\mathcal{C}(A)$ is an optimal classical $(r,\delta)$-LRC iff one of the following holds:

\underline{Case I} ($D_{N-1}(A)=1$):
\begin{itemize}
\item[(1)] $\mathcal{C}_1=\ldots=\mathcal{C}_{N}$ and $d_1=\ldots=d_{N}=\delta$;
\item[(2)] $\big\lceil \frac{Nk_{1}}{r}\big\rceil=N\big\lceil \frac{k_1}{r}\big\rceil$.
\end{itemize}

\underline{Case II} ($D_{N-1}(A)=2$):
\begin{itemize}
\item[(1)] $\mathcal{C}_1=\ldots=\mathcal{C}_{N-1}$, $d_1=\ldots=d_{N-1}=\delta$, and $d_N\leq 2\delta$;
\item[(2)] $\big\lceil \frac{(N-1)k_1+k_N}{r}\big\rceil=(N-1)\big\lceil \frac{k_1}{r}\big\rceil+\big\lceil\frac{k_N}{r}\big\rceil$.
\end{itemize}
\end{theorem}
Note that $d(\mathcal{C}(A))=d_N$ in both cases.

The next lemma characterizes when $\mathcal{C}(A)$ is dual-containing.

\begin{lemma}\label{coro-comp}
Let $\mathcal{C}(A):=[\mathcal{C}_1,\ldots,\mathcal{C}_{N}]\cdot A$, where $A$ is an $N\times N$ invertible matrix over $\mathbb{F}_{q^2}$ (resp. $\mathbb{F}_{q}$) with odd $q$, and $\mathcal{C}_1\supseteq \ldots\supseteq \mathcal{C}_{N}$. Then $\mathcal{C}(A)$ is Hermitian dual-containing (resp. Euclidean dual-containing) iff
\begin{align}
\mathcal{C}_i^{\perp_{\mathrm{H}}}\subseteq \mathcal{C}_{\tau(i)},\; (\text{resp. }\mathcal{C}_i^{\perp_{\mathrm{E}}}\subseteq \mathcal{C}_{\tau(i)}),\;i\in [N], \label{dual-x1}
\end{align}
where $\tau\in \mathrm{Sym}_N$ satisfies Eqs.~\eqref{eq-t11} and \eqref{eq-t12} (resp. Eqs.~\eqref{eq-t1} and \eqref{eq-t2}) for $AA^\dag$ (resp. $AA^\top$).
\end{lemma}
\begin{proof}
We prove the Hermitian case and the Euclidean case can be shown similarly. By Lemma~\ref{theorem13}, there exists a unit lower triangular $L$ such that $LAA^{\dag}L^{\dag}=DP_\tau$ is $\tau$-monomial. Since $\mathcal{C}(A)$ is nested, $\mathcal{C}(A)=\mathcal{C}(LA)$, so we may assume $AA^{\dag}=DP_\tau$. By Proposition~\ref{proposition4-x1}, $\mathcal{C}(A)^{\bot_{\mathrm{H}}}=\big[\mathcal{C}_{1}^{\bot_{\mathrm{H}}},\ldots, \mathcal{C}_{N}^{\bot_{\mathrm{H}}}\big]\cdot (A^{-1})^{\dag}$. Using $AA^{\dag}=DP_\tau$, we have $(A^{-1})^{\dag}=P_\tau D^{-1}A$, so $\mathcal{C}(A)^{\bot_{\mathrm{H}}}=\big[\mathcal{C}_{\tau(1)}^{\bot_{\mathrm{H}}},\ldots, \mathcal{C}_{\tau(N)}^{\bot_{\mathrm{H}}}\big]\cdot A$. Thus,
$$\mathcal{C}(A)^{\bot_{\mathrm{H}}}\subseteq \mathcal{C}(A) \iff \big[\mathcal{C}_{\tau(1)}^{\bot_{\mathrm{H}}},\ldots,\mathcal{C}_{\tau(N)}^{\bot_{\mathrm{H}}}\big]\cdot A\subseteq [\mathcal{C}_1,\ldots,\mathcal{C}_{N}]\cdot A \iff \mathcal{C}_{\tau(i)}^{\perp_{\mathrm{H}}}\subseteq \mathcal{C}_{i},\;i\in [N].$$
Since $\tau^2=1$ by ~\cite[Lemma 1]{CaoZhou2025}, these conditions are equivalent to~\eqref{dual-x1}.
\end{proof}

Recall next definition relates to purity of $\mathcal{C}(A)$.

\begin{definition}\cite[Definition 4]{CaoZhou2025-mp}\label{defn-x}
Let $\mathcal{C}\subseteq \mathbb{F}_q^n$. If there exists $\mathbf{c}\in \mathcal{C}\backslash \mathcal{C}^{\bot_{\text{H}}}$ (resp. $\mathbf{c}\in \mathcal{C}\backslash \mathcal{C}^{\bot_{\text{E}}}$) with $\mathrm{wt}(\mathbf{c})=\mathrm{d}(\mathcal{C})$, then $\mathcal{C}$ is \emph{Hermitian (resp. Euclidean) dual non-degenerate}. Otherwise, we call it \emph{dual degenerate}.
\end{definition}

Review the result given in \cite[Lemma 8]{CaoZhou2025-mp} as follows.

\begin{lemma}\label{purity-1}
Let $\mathcal{C}(A):=[\mathcal{C}_1, \ldots, \mathcal{C}_{N}]\cdot A$, where $A$ is $N\times N$ invertible over $\mathbb{F}_{q^2}$ (resp. $\mathbb{F}_{q}$), $\mathcal{C}_1\supseteq \ldots\supseteq \mathcal{C}_{N}$, and $\mathcal{C}_{N}$ is Hermitian (resp. Euclidean) dual non-degenerate with $D_i(A)d_i\geq d_N$ for every $i\in [N-1]$. Then $\mathcal{C}(A)$ is also Hermitian (resp. Euclidean) dual non-degenerate.
\end{lemma}

\section{Structure Theorem for Optimal Classical $(r,\delta)$-LRCs with $d=\delta$ and Its Application}\label{sec:structure}
This section presents a structural theorem for optimal classical $(r,\delta)$-LRCs with minimum distance $d=\delta$. We first recall the decomposition theorem from~\cite[Theorem 3.6]{ZhouCao2025-Opt}.

Let $\mathcal{C}$ be an $[n, k, d]_q$ linear code with generator matrix $G=(\mathbf{c}_1,\ldots,\mathbf{c}_n)$. Define the canonical set
\begin{align}
C=\{(1,\mathbf{c}_1),\ldots,(n,\mathbf{c}_n)\}\subseteq [n]\times \mathbb{F}_{q}^k. \label{setC}
\end{align}

\begin{theorem}[Decomposition Theorem~\cite{ZhouCao2025-Opt}]\label{Stru}
Suppose $\mathcal{C}$ is an optimal $(r,\delta)$-LRC with parameters $[n,k,d]_q$, and $C$ is as in~\eqref{setC}. Then $C$ belongs to one of two decompositions:

\underline{Case (I)}:
$$C=C_1\cup\ldots\cup C_{t-1}\cup \{(j_1,\mathbf{c}_{j_1}),\ldots,(j_{s_t},\mathbf{c}_{j_{s_t}})\}\cup U,$$
where $t=\lceil k/r\rceil$, $C_i\subseteq C$, $\{j_1,\ldots,j_{s_t}\}\subseteq [n]$, and $\{(j_1,\mathbf{c}_{j_1}),\ldots,(j_{s_t},\mathbf{c}_{j_{s_t}})\}$ is contained in some $T\subseteq C$ such that $\mathcal{C}|_{T}$ is a local protection code, and
\begin{itemize}
\item[(1)] Each $\mathcal{C}|_{C_i}$ ($i\in [t-1]$) is a local protection code and an MDS code $[n_i\leq (r+\delta-1),k_i,\delta]$;
\item[(2)] Rank-Size Equations: For all $i\in [t-1]$,
\begin{align}
1\leq \rank(\cup_{j=1}^i C_j)-\rank(\cup_{j=1}^{i-1} C_j)=|\cup_{j=1}^i C_j|-|\cup_{j=1}^{i-1} C_j|-(\delta-1), \label{rank-size-x1}
\end{align}
with $C_0:=\emptyset$;
\item[(3)]
\begin{align}
\rank(\cup_{j=1}^{t-1} C_j\cup \{(j_1,\mathbf{c}_{j_1}),\ldots,(j_{s_t},\mathbf{c}_{j_{s_t}})\})=\rank(\cup_{j=1}^{t-1} C_j)+s_t=k-1; \label{rank-size-x2}
\end{align}
\item[(4)] $U\cap(C_1\cup\ldots\cup C_{t-1}\cup \{(j_1,\mathbf{c}_{j_1}),\ldots,(j_{s_t},\mathbf{c}_{j_{s_t}})\})=\emptyset$ and $|U|=d(\mathcal{C})$.
\end{itemize}

\underline{Case (II)}:
$$C=C_1\cup \ldots\cup C_{t} \cup U,$$
where $t=\lceil k/r\rceil -1$, $C_i\subseteq C$, and
\begin{itemize}
\item[(1)] Each $\mathcal{C}|_{C_i}$ ($i\in [t]$) is a local protection code and an MDS code $[n_i\leq (r+\delta-1),k_i,\delta]$;
\item[(2)] For all $i\in [t]$,
\begin{align}
1\leq \rank(\cup_{j=1}^i C_j)-\rank(\cup_{j=1}^{i-1} C_j)=|\cup_{j=1}^i C_j|-|\cup_{j=1}^{i-1} C_j|-(\delta-1), \label{rank-size-x3}
\end{align}
with $C_0:=\emptyset$;
\item[(3)] $\rank(C_1\cup \ldots\cup C_{t})=k-1$;
\item[(4)] $U\cap (\cup_{j=1}^{t} C_j)=\emptyset$ and $|U|=d(\mathcal{C})$.
\end{itemize}

Conversely, if $\mathcal{C}$ is just a code with parameters $[n,k,d]_q$ exhibiting the decomposition of Case (I) and for every $(i,\mathbf{c}_{i})\in \{(j_1,\mathbf{c}_{j_1}),\ldots,(j_{s_t},\mathbf{c}_{j_{s_t}})\}\cup U$, the $i$th symbol has $(r,\delta)$-locality, then $\mathcal{C}$ is an optimal $(r,\delta)$-LRC. Similarly, if $\mathcal{C}$ has a Case (II) decomposition and every $(i,\mathbf{c}_{i})\in U$ has $(r,\delta)$-locality, then $\mathcal{C}$ is also optimal.
\end{theorem}

Applying this theorem yields the following result.

\begin{theorem}\label{Stru-x1}
Suppose $\mathcal{C}$ is an optimal $(r,\delta)$-LRC with minimum distance $d=\delta$, and $C$ is as in~\eqref{setC}. Then $C$ admits the following decomposition
$$C=C_1\cup\ldots \cup C_{t},$$
where $t=\lceil k/r\rceil$ and each $\mathcal{C}|_{C_i}$ ($i\in [t]$) is a local protection code that is an MDS code $[n_i\leq r+\delta-1,k_i,\delta]$.
\end{theorem}
\begin{proof}
By Theorem~\ref{Stru}, $C$ belongs to Case I or Case II.

If $C$ belongs to Case I:
$$C=C_1\cup\ldots\cup C_{t-1}\cup \{(j_1,\mathbf{c}_{j_1}),\ldots,(j_{s_t},\mathbf{c}_{j_{s_t}})\}\cup U,$$
where $\{(j_1,\mathbf{c}_{j_1}),\ldots,(j_{s_t},\mathbf{c}_{j_{s_t}})\}\subseteq T$ and $\mathcal{C}|_{T}$ is a local protection code. Denote $C_t=T$. If $\rank(\cup_{j=1}^t C_j)=k-1$, then $C$ also fits Case II which will be discussed below. If $\rank(\cup_{j=1}^t C_j)=k$, let $S=C_1\cup\ldots\cup C_{t-1}\cup \{(j_1,\mathbf{c}_{j_1}),\ldots,(j_{s_t},\mathbf{c}_{j_{s_t}})\}$ and $V:=C_t\backslash S$. Then $V\subseteq U$ and $|V|\leq \delta$. If $|V|\leq\delta-1$, since $\mathcal{C}_t$ is a local protection code, we would have $\rank(\cup_{j=1}^t C_j)=\rank(S)=k-1$, which contradicts with $\rank(\cup_{j=1}^t C_j)=k$. Thus $|V|=\delta$, so $V=U$ and $C=C_1\cup\ldots\cup C_{t}$. Moreover, each $\mathcal{C}|_{C_i}$ is an MDS code with minimum distance $\delta$ by following Theorem~\ref{stru-MDS}.

If $C$ belongs to Case II, say $C=C_1\cup\ldots\cup C_{s}\cup U$ with $s=\lceil k/r\rceil-1$, then we can find a local protection code $C_{s+1}$ such that $\rank(\cup_{j=1}^{s+1} C_j)=k$. By definition, we have $t=s+1=\lceil k/r\rceil$. Similarly, let $V':=C_t\backslash \cup_{i=1}^{t-1}C_i$. Then $V'\subseteq U$ and $|V'|\leq \delta$. If $|V'|\leq\delta-1$, since $C_t$ is a local protection code, we have $\rank(\cup_{j=1}^t C_j)=k-1$, which contradicts with $\rank(\cup_{j=1}^t C_j)=k$. Thus $|V'|=\delta$, so $V'=U$ and $C=C_1\cup\ldots\cup C_{t}$. Moreover, each $\mathcal{C}|_{C_i}$ is an MDS code with minimum distance $\delta$ by following Theorem~\ref{stru-MDS}.
\end{proof}

\begin{theorem}[\cite{ZhouCao2025-Opt}]\label{stru-MDS}
Every local protection code of an optimal $(r,\delta)$-LRC is an MDS code with parameters $[n\leq r+\delta-1,n+1-\delta,\delta]_{q}$.
\end{theorem}

\subsection{Quantum $(r,\delta)$-LRCs Induced by Optimal $(r,\delta)$-LRCs with Minimum Distance $\delta$ Are Always Pure}
With the structural theorem at hand, we can now prove the following result.

\begin{theorem}\label{least-pure-x1}
Suppose that $\mathcal{C}$ is an optimal $(r,\delta)$-LRC with minimum distance $\delta$ and that $\mathcal{C}$ is Euclidean or Hermitian dual-containing. Then the quantum code induced by $\mathcal{C}$ is pure.
\end{theorem}
\begin{proof}
We treat the Euclidean case and the Hermitian case can be shown similarly. Let $C$ be the set defined in~\eqref{setC}. By Theorem~\ref{Stru-x1}, $C$ admits a decomposition
\begin{align}
C=C_1\cup\ldots\cup C_{t-1}\cup C_{t}, \label{stru-min}
\end{align}
where $t=\lceil k/r\rceil$ and each $\mathcal{C}|_{C_i}$ is a local protection code and an MDS code with parameters $[n_i\leq r+\delta-1,k_i,\delta]$. Write the parity-check matrices of these codes as
\begin{align}
H_1=(A_{1,1}, A_{1,2}), \;H_i=(A_{i,1},A_{i,2},A_{i,3})\;(2\leq i\leq t-1),\;H_t=(A_{t,1}, A_{t,2}).
\end{align}
In view of \eqref{stru-min}, we may assume that the following matrix is part of parity-check matrix of $\mathcal{C}$ without loss of generality(here ``part of'' means every row vector of $H$ below belongs to $\mathcal{C}^{\perp_\text{E}}$),
\begin{align}
H=\begin{pmatrix}
A_{1,1}& A_{1,2} & & & & & & &\\
& A_{2,1}&A_{2,2} &A_{2,3} & & & & &\\
& & A_{3,1} &A_{3,2}& A_{3,3}& & & &\\
& & & & \ddots & & & &\\
& & & & & A_{t-1,1}&A_{t-1,2}&A_{t-1,3}& \\
& & & & & & & A_{t,1}&A_{t,2}
\end{pmatrix}. \label{pari-tempt-x1}
\end{align}
Assume $\mathcal{C}$ has parameters $[n,k,\delta]_q$. Since $\mathcal{C}$ is optimal with $d=\delta$, the Singleton-like bound gives $n-k=t(\delta-1)$. Moreover, the rank-size equations give $|C_{i+1}\backslash (C_1\cup \ldots\cup C_{i})|\geq \delta$ for $i\in [t-1]$, so $\rank(H)=n-k$. Hence $H$ is indeed a parity-check matrix of $\mathcal{C}$.

For $i\in[t]$, set $S_i=C_i\backslash (C_1\cup \ldots\cup C_{i-1}\cup C_{i+1}\cup \ldots\cup C_{t})$. By the Decomposition Theorem, $|S_i|\geq \delta$. Suppose that there exists some $i_0$ satisfying $n_{i_0}>2\delta-2$, and write $S_{i_0}=\{\mathbf{h}_{i_1},\mathbf{h}_{i_1+1},\ldots, \mathbf{h}_{i_1+m}\}$ with $m+1=|S_{i_0}|\ge\delta$. Let $\mathcal{D}$ be the code with parity-check matrix $H_{i_0}'=(\mathbf{h}_{i_1},\ldots,\mathbf{h}_{i_1+m})$. This code has length $m+1$ by definition. Note that any $\delta-1$ columns of $H$ are linear independent, this implies that any $\delta-1$ columns of $H_{i_0}'$ are also linear independent. Hence, $\mathcal{D}$ is an MDS code with minimum distance $\delta$. Thus, there exists $\mathbf{c}_{i_0}\in \mathcal{D}$ with $\mathrm{wt}(\mathbf{c}_{i_0})=\delta$.

Let $\widetilde{\mathbf{c}_{i_0}}\in \mathbb{F}^n$ be the extension of $\mathbf{c}_{i_0}$ by adding zero value to the index of $[n]\backslash S_{i_0}$. Since the columns indexed by $S_{i_0}$ occur only in the $i_0$-th block row of $H$ and $H_{i_0}'\mathbf{c}_{i_0}^\top=\mathbf{0}$, we have $\widetilde{\mathbf{c}_{i_0}}\in \mathcal{C}$.

We claim that $\widetilde{\mathbf{c}_{i_0}}\notin \mathcal{C}^{\perp_\text{E}}$. Suppose the contrary, so that $\widetilde{\mathbf{c}_{i_0}}=\sum_{i=1}^{n-k}\lambda_i \mathbf{n}_i$, where $\mathbf{n}_i$ are the rows of $H$. Since $|S_i|\geq \delta$ for $i\neq i_0$ and the MDS property of the corresponding blocks, we have $\lambda_i=0$ for $1\leq i \leq (i_0-1)(\delta-1)$ and $i_0(\delta-1)+1\leq i \leq n-k$. Consequently, the restriction of $\widetilde{\mathbf{c}_{i_0}}$ to $C_{i_0}$ is a linear combination of the rows of $H_{i_0}$, i.e., it belongs to $\mathcal{C}|_{C_{i_0}}^{\perp_\text{E}}$. Hence $d(\mathcal{C}|_{C_{i_0}}^{\perp_\text{E}})\leq \text{wt}(\widetilde{\mathbf{c}_{i_0}})=\delta$. But $\mathcal{C}|_{C_{i_0}}$ is an MDS code with parameters $[n_{i_0},n_{i_0}-\delta+1,\delta]$, so its Euclidean dual code is also MDS code with minimum distance $n_{i_0}-\delta+2>\delta$, which contradicts with previous fact $d(\mathcal{C}|_{C_{i_0}}^{\perp_\text{E}})\leq \delta$. Therefore, $\widetilde{\mathbf{c}_{i_0}}\in \mathcal{C}\backslash \mathcal{C}^{\perp_\text{E}}$ with $\mathrm{wt}(\widetilde{\mathbf{c}_{i_0}})=\delta$, and $\mathcal{C}$ induces a pure quantum code.

It remains to consider the case $n_{i}\leq 2\delta-2$ for all $i\in [t]$. We claim that $\mathcal{C}$ has parameters $[2t(\delta-1),t(\delta-1),\delta]_q$ in this case. Indeed, $n\leq \sum_i n_i\le 2t(\delta-1)$ in this case. If $n<2t(\delta-1)$, say $n=2t(\delta-1)-s$ with $s>0$, then $k=n-t(\delta-1)=t(\delta-1)-s$. Since $\mathcal{C}$ is Euclidean dual-containing, we have $2k\geq n$, but $2k=2t(\delta-1)-2s<2t(\delta-1)-s=n$, a contradiction. Hence $n=2t(\delta-1)$ and $k=t(\delta-1)=n/2$, so $\mathcal{C}=\mathcal{C}^{\perp_\text{E}}$, which also implies that $\mathcal{C}$ induces a pure quantum code.
\end{proof}

\section{Purity Criteria for Nested MP Codes}
In this section we present three purity criteria for nested MP codes.

\subsection{First Purity Criterion: Counting the Lengths of Local Protection Codes}
We begin with a general result for optimal $(r,\delta)$-LRCs.

\begin{theorem}\label{non-dege-x1}
Let $\mathcal{C}$ be an optimal $(r,\delta)$-LRC satisfying
\begin{itemize}
\item[(1)] $t=\lceil k/r\rceil\geq 3$;
\item[(2)] $C=\cup_{i=1}^t C_i$, where each $C_i$ is a local protection code;
\item[(3)] writing $|C_i|=r_i+\delta-1$, one has $\min\{r_i+1\mid i\in [t]\}>d$.
\end{itemize}
Then $\mathcal{C}$ is both Euclidean dual non-degenerate and Hermitian dual non-degenerate.
\end{theorem}
\begin{proof}
We treat Euclidean dual-containing case and the Hermitian dual-containing case can be shown similarly. For $i\in[t]$, set $S_i=C_i\backslash (\cup_{j\neq i}^t C_j)$. We first claim that there exists some $i_0$ satisfies $|S_{i_0}|\geq d$. Suppose, on the contrary, that $|S_i|\leq d-1$ for all $i\in [t]$.  Note that $\sum_{i=1}^t |S_i|\geq n-(\sum_{i=1}^t |C_i|-|\cup_{j=1}^t C_j|)=2n-\sum_{i=1}^t |C_i|$ and $|C_i|\leq r+\delta-1$, we obtain
\begin{align}
\sum_i |S_i|\geq 2n-t(r+\delta-1). \label{pure-count-x1}
\end{align}
Write $k=tr-u$ with $0\leq u\leq r-1$. The Singleton-like bound gives $n=t(r+\delta-1)+d-u-\delta$. Combining this with~\eqref{pure-count-x1}, we obtain $\sum_i |S_i|\geq t(r+\delta-1)+2d-2u-2\delta$. Since $|S_i|\leq d-1$, this yields $t(d-1)\geq t(r+\delta-1)+2d-2u-2\delta$, which is equivalent to
\begin{align}
t(r+\delta-d)\leq 2(u+\delta-d). \label{pure-count-x2}
\end{align}
Note that $t\geq 3$ and $r+\delta-d>u+\delta-d$ due to $r>u$, hence the left-hand side exceeds the right-hand side, a contradiction. Thus, after relabelling if necessary, we can assume
\begin{align}
|S_{1}|\geq d. \label{pure-count-x3}
\end{align}

Next, let $C_i'=C_i\backslash C_1$ for $i\geq2$, let $S_i'=C_i'\backslash \cup_{j\notin\{1,i\}}^t C_j'$, and let $T=\cup_{i=2}^t C_i'$. Then, we have $|T|\geq n-(r+\delta-1)$. We claim that there exists some $j_0\geq2$ satisfies $|S_{j_0}'|\geq d$. Suppose $|S_i'|\leq d-1$ for all $i\geq2$. Directly, we have $\sum_{i=2}^t |S_i'|\geq 2|T|-(t-1)(r+\delta-1)$. Using $|T|\geq n-(r+\delta-1)$ and $n=t(r+\delta-1)+d-u-\delta$, we obtain $(t-1)d \geq (t-1)(r+\delta-1)+2d-2u-2\delta$, i.e., we obtain
\begin{align}
(t-1)(r+\delta-d)\leq 2(u+\delta-d). \label{pure-count-x6}
\end{align}
Since $t-1\geq2$ and $r+\delta-d>u+\delta-d$, the left-hand side exceeds the right-hand side, a contradiction. Hence, after relabelling if necessary,
\begin{align}
|S_{2}'|\geq d. \label{pure-count-x7}
\end{align}

We now construct a codeword $\mathbf{c}\in \mathcal{C}\backslash \mathcal{C}^{\perp_\text{E}}$ with $\mathrm{wt}(\mathbf{c})=d$. By Theorem~\ref{stru-MDS}, each $C_i$ is an MDS code with minimum distance $\delta$. Write the parity-check matrices for $\{C_i\}_{i=1}^t$ as
\begin{align}
H_1=(A_{1,1}, A_{1,2}),\;H_i=(A_{i,1},A_{i,2},A_{i,3})\;(2\leq i\leq t-1),\;H_t=(A_{t,1}, A_{t,2}).
\end{align}
Then, we can assume that $\mathcal{C}$ has a parity-check matrix $H$ of the following form without loss of generality:
\begin{align}
H=
\left (
\begin{array}{cccc cccc ccc}
A_{1,1}& A_{1,2} & & & & & & &\\
& A_{2,1}&A_{2,2} &A_{2,3} & & & & &\\
& & A_{3,1} &A_{3,2}& A_{3,3}& & & &\\
& & & & \ddots & & & &\\
& & & & & A_{t-1,1}&A_{t-1,2}&A_{t-1,3}&\\
& & & & & & & A_{t,1}&A_{t,2}\\
B_{1}& B_{2}&B_{3}&\cdots&\cdots&\cdots &\cdots &\cdots& B_{2t}&B_{2t+1}
\end{array}
\right ). \label{uni-form-x1}
\end{align}
The first $t(\delta-1)$ rows are linearly independent. Since $\mathcal{C}$ is optimal, we have $n-k=t(\delta-1)+(d-\delta)$, so the bottom block matix $B=(B_1,\ldots,B_{2t+1})$ has exactly $l=d-\delta$ rows. Because $|S_1|\geq d$ and any $d-1$ columns of $H$ are linearly independent, the code with parity-check matrix $\begin{pmatrix}A_{1,1}\\ B_1\end{pmatrix}$ has minimum distance $d$. Choose a codeword $\mathbf{c}_1$ of that code with $\mathrm{wt}(\mathbf{c}_1)=d$, and let $\mathbf{c}\in \mathbb{F}^n$ be the extension of $\mathbf{c}_1$ by adding zero value to the index of $[n]\backslash S_1$, where $n$ is the length of $\mathcal{C}$. Then $\mathbf{c}\in \mathcal{C}$ and $\mathrm{wt}(\mathbf{c})=d$ by definition of $\mathbf{c}_1$.

It remains to show that $\mathbf{c}\notin \mathcal{C}^{\perp_\text{E}}$. Suppose that $\mathbf{c}=\sum_{i=1}^{n-k}\lambda_i \mathbf{n}_i$, where $\mathbf{n}_i$ are the rows of $H$. Since $|S_2'|\geq d$, the code with parity-check matrix $\begin{pmatrix}A_{2,2}\\ B_3\end{pmatrix}$ is MDS code, which implies $\lambda_{t(\delta-1)+i}=0$ for $1\leq i\leq l$. Consequently, the restriction of $\mathbf{c}_1$ to $C_1$ lies in the code generated by $(A_{1,1}, A_{1,2})$, which has parameters $[r_1+\delta-1,\delta-1,r_1+1]$. Hence $\mathrm{wt}(\mathbf{c}_1)\geq r_1+1>d$, contradicting with $\mathrm{wt}(\mathbf{c}_1)=d$. Therefore $\mathbf{c}\notin \mathcal{C}^{\perp_\text{E}}$, which proves the Euclidean case.
\end{proof}

\begin{remark}\label{rk-partiy-x1}
In the general case \(C=\cup_{i=1}^t C_{i}\) where the local protection codes overlap more extensively, one can examine the indices in \(C_{i}\) and apply a completely parallel argument to the above proof. Thus, we omit the details here.

The theorem shows that for an optimal $(r,\delta)$-LRC with $C=\cup_{i=1}^t C_i$ and $t\geq3$, the induced quantum code can be impure only when \(\min\{r_i+1|\;i\in [t]\}=d\). In the next section, we will demonstrate that impure quantum codes can occur in this case.
\end{remark}

We recall the proof of following result, which was obtained in~\cite{CaoZhou2026-imp}.

\begin{lemma}[\cite{CaoZhou2026-imp}]\label{basic-ineq}
If $\mathcal{C}$ is an $(r,\delta)$-LRC that is Euclidean or Hermitian dual-containing, then $d(\mathcal{C})\leq r+1$.
\end{lemma}
\begin{proof}
We treat Hermitian dual-containing case and the Euclidean dual-containing case can be shown similarly. By Lemma~\ref{local}, there exists a partial parity-check matrix $H'$ of $\mathcal{C}$ with $|\mathrm{supp}(H')|\leq r+\delta-1$ such that any $\delta-1$ columns are linearly independent. The code generated by $H'$ has parameters $[n'\leq r+\delta-1,k'\geq \delta-1,d']$ with $d'\leq n'-k'+1\leq r+1$. Hence, we can find a codeword $\mathbf{c}$ belonging to this code with $\text{wt}(\mathbf{c})=d'$. Let $\widetilde{\mathbf{c}}\in \mathbb{F}^n$ be the extension of $\mathbf{c}$ by adding zero value to the other index, we obtain $\widetilde{\mathbf{c}}\in \mathcal{C}$ due to $\mathcal{C}$ is Hermitian dual-containing. So $d(\mathcal{C})\leq d'\leq r+1$.
\end{proof}

Applying Theorem~\ref{Stru-x1} to nested MP codes, we obtain the following corollary.

\begin{corollary}\label{coro-purity-x1}
Let $\mathcal{C}(A):=[\mathcal{C}_1,\ldots,\mathcal{C}_{N}]\cdot A$, where $A$ is an $N\times N$ invertible matrix over $\mathbb{F}_{q^2}$ (resp. $\mathbb{F}_{q}$), suppose each $\mathcal{C}_i$ is an optimal classical $(r,\delta)$-LRC, and $\mathcal{C}_1\supseteq \ldots\supseteq \mathcal{C}_{N}$. If the following conditions hold:
\begin{itemize}
\item[(1)] $t=\lceil \dim(\mathcal{C}_1)/r\rceil\geq 2$;
\item[(2)] for the code $\mathcal{C}_N$ with the set $C_N$ as in~\eqref{setC}, one has $C_N=\cup_{i=1}^t C_{N,i}$, where each $C_{N,i}$ is a local protection code such that $|C_{N,i}|>d_N+\delta-2$;
\item[(3)] $\mathcal{C}(A)$ is Hermitian dual-containing (resp. Euclidean dual-containing) and it is an optimal $(r,\delta)$-LRC,
\end{itemize}
then $\mathcal{C}(A)$ induces a pure quantum $(r,\delta)$-LRC.
\end{corollary}
\begin{proof}
We treat Hermitian dual-containing case and the Euclidean dual-containing case can be shown similarly. Since $\mathcal{C}(A)$ is dual-containing, Lemma~\ref{basic-ineq} gives $r+1\ge d(\mathcal{C}(A))=d_N$. Hence, $\mathcal{C}(A)$ satisfies the conditions of following Lemma~\ref{key-equ-x1}, which yields $\lceil k_1/r\rceil=\lceil k_N/r\rceil$. By Theorem~\ref{thm-comp}, $\lceil\dim(\mathcal{C}(A))/r\rceil=N\lceil k_1/r\rceil\geq 4$. Conditions (1)--(3) now show that $\mathcal{C}(A)$ satisfies all the assumptions of Theorem~\ref{non-dege-x1}, which gives the desired conclusion.
\end{proof}

\begin{remark}\label{rk-purity-x11}
This criterion applies when $\mathcal{C}(A)$ is a union of intersecting local protection codes, and hence it differs from~\cite[Theorem 4.3]{CaoZhou2026-imp}. It also differs from \cite[Theorem 3.2]{CaoZhou2026-imp} because there is no need for inequality between \(t\) and \(r\), \(\delta\), and \(d\) in the above corollary.
\end{remark}

\subsection{Second Purity Criterion: Comparing $d(\mathcal{C}_1^{\perp_{\mathrm{E}}})$ with $d(\mathcal{C}_N)$}
\begin{theorem}\label{thm-pure-xx1}
Let $\mathcal{C}(A):=[\mathcal{C}_1,\ldots,\mathcal{C}_{N}]\cdot A$, where $A$ is an $N\times N$ invertible matrix over $\mathbb{F}_{q^2}$ (resp. $\mathbb{F}_{q}$) with odd $q$, suppose each $\mathcal{C}_i$ is an optimal classical $(r,\delta)$-LRC, and $\mathcal{C}_1\supseteq \ldots\supseteq \mathcal{C}_{N}$. If the following conditions hold:
\begin{itemize}
\item[(1)] $\mathcal{C}(A)$ is an optimal classical $(r,\delta)$-LRC that is Hermitian dual-containing (resp. Euclidean dual-containing);
\item[(2)] $d(\mathcal{C}_1^{\perp_\mathrm{H}})>d(\mathcal{C}_{N})$ (resp. $d(\mathcal{C}_1^{\perp_\mathrm{E}})>d(\mathcal{C}_{N})$),
\end{itemize}
then $\mathcal{C}(A)$ induces an optimal pure quantum $(r,\delta)$-LRC.
\end{theorem}
\begin{proof}
We only treat the Hermitian case and the Euclidean case can be shown similarly. If $d_N=\delta$, then $d(\mathcal{C}(A))=\delta$, and hence $\mathcal{C}(A)$ induces pure quantum code by Theorem~\ref{least-pure-x1}. So we suppose that $d_N>\delta$. By Lemma~\ref{theorem13}, there exists a unit lower triangular matrix $L$ with $LA(LA)^\dag=DP_\tau$. Since $\mathcal{C}(A)$ is nested, we have $\mathcal{C}(A)=\mathcal{C}(LA)$. Hence, we can assume that $AA^\dag=DP_\tau$. Then $\mathcal{C}(A)^{\bot_{\mathrm{H}}}=[\mathcal{C}_{\tau(1)}^{\bot_{\mathrm{H}}},\ldots, \mathcal{C}_{\tau(N)}^{\bot_{\mathrm{H}}}]\cdot A$ by Proposition~\ref{proposition4-x1}.

Write $\mathbf{e}_{N}=(0,\ldots,0,1)\in \mathbb{F}_{q^2}^N$, and let $\mathbf{n}_i$ be the $i$th row of $A$. Since $A$ is invertible, $\mathbf{e}_{N}=\sum_{i=1}^N \lambda_i \mathbf{n}_i$ for some $\lambda_i\in \mathbb{F}_{q^2}^N$. Because $d(\mathcal{C}(A))=d_N>\delta$, Case I of Theorem~\ref{thm-comp} is impossible, so Case II holds. Thus, $D_{N-1}(A)=2$, which implies $\lambda_N\neq 0$. We claim that there exists some $i_0<N$ satisfies $\lambda_{i_0}\neq 0$. If $\lambda_i=0$ for all $i<N$, then we have $\mathbf{n}_N=\lambda_N^{-1} \mathbf{e}_{N}$. Now, the equation $AA^\dag=DP_\tau$ implies $a_{i,N}=0$ for $i<N$. Hence $A=\mathrm{diag}(B,\lambda_N^{-1})$, so $\mathcal{C}(A)=\mathcal{C}(B)\oplus \mathcal{C}_N$, which implies $d(\mathcal{C}(A))\leq d(\mathcal{C}(B))=\delta$, a contradiction.

We now construct a codeword $\mathbf{c}\in \mathcal{C}(A)\backslash \mathcal{C}(A)^{\perp_\text{H}}$ with $\mathrm{wt}(\mathbf{c})=d_N$. Choose $\mathbf{c}_N\in \mathcal{C}_N$ with $\mathrm{wt}(\mathbf{c}_N)=d_N$ and set $\mathbf{c}=(\lambda_1 \mathbf{c}_N,\ldots, \lambda_N \mathbf{c}_N)\cdot A$. Since $\sum_i^N \lambda_i a_{i,j}$ is the $j$-th entry of $\mathbf{e}_N$, we obtain $\mathbf{c}= (\mathbf{0},\ldots,\mathbf{0},\mathbf{c}_N)$, so $\mathrm{wt}(\mathbf{c})=d_N$. Suppose that $\mathbf{c}\in \mathcal{C}(A)^{\perp_\text{H}}$. Then $(\lambda_1 \mathbf{c}_N,\ldots, \lambda_N \mathbf{c}_N)\in [\mathcal{C}_{\tau(1)}^{\bot_{\mathrm{H}}},\ldots,\mathcal{C}_{\tau(N)}^{\bot_{\mathrm{H}}}]\cdot I_N$. Since $\lambda_{i_0},\lambda_N\neq0$, we get $\mathbf{c}_N\in \mathcal{C}_{\tau(i_0)}^{\bot_{\mathrm{H}}}$ and $\mathbf{c}_N\in \mathcal{C}_{\tau(N)}^{\bot_{\mathrm{H}}}$. As $\tau$ is bijective and $\mathcal{C}_1=\ldots=\mathcal{C}_{N-1}$, one of $\tau(i_0),\tau(N)$ must belong to $[N-1]$, so $\mathbf{c}_N\in \mathcal{C}_{1}^{\bot_{\mathrm{H}}}$. Hence $d(\mathcal{C}_{1}^{\bot_{\mathrm{H}}})\leq d_N$, which contradicts with (2). Thus $\mathbf{c}\notin \mathcal{C}(A)^{\perp_\text{H}}$, and hence $\mathcal{C}(A)$ induces pure quantum code.
\end{proof}

\begin{remark}\label{rk-purity-x12}
This criterion also applies to unions of intersecting local protection codes, hence it differs from Theorem \cite[Theorem 4.3]{CaoZhou2026-imp}. Moreover, since \(d(\mathcal{C}_1^{\perp_{\mathrm{H}}})>d(\mathcal{C}_{N})\) does not imply \(d(\mathcal{C}(A)^{\perp_{\mathrm{E}}})>d(\mathcal{C}(A))\) directly, this criterion differs from the one derived using this approach.
\end{remark}

To apply above theorem, we introduce following two lemmas.
\begin{lemma}\label{key-equ-x1}
Let $\mathcal{C}(A)=[\mathcal{C}_1,\ldots,\mathcal{C}_{N}]\cdot A$, where $A$ is an $N\times N$ invertible matrix over $\mathbb{F}_{q}$, suppose each $\mathcal{C}_i$ is an optimal classical $(r,\delta)$-LRC, and $\mathcal{C}_1\supseteq \ldots\supseteq \mathcal{C}_{N}$. If $\mathcal{C}(A)$ is an optimal $(r,\delta)$-LRC and $r+1\geq d_N$, then $\lceil k_1/r\rceil=\lceil k_N/r\rceil$.
\end{lemma}
\begin{proof}
Let $t_1=\lceil k_1/r\rceil$ and $t_N=\lceil k_N/r\rceil$. Since $k_1\geq k_N$, we have $t_1\geq t_N$. Suppose that $t_1> t_N$. Theorem~\ref{thm-comp} gives $d_1=\delta$. Since $\mathcal{C}_1$ and $\mathcal{C}_N$ are optimal, we obtain
$$k_1=n+1-\delta-(t_1-1)(\delta-1),\quad k_N=n+1-d_N-(t_N-1)(\delta-1).$$
Hence $k_1-k_N=d_N-\delta-(t_1-t_N)(\delta-1)$, which is equivalent to
\begin{align}
d_N=(t_1-t_N+1)(\delta-1)+(k_1-k_N+1). \label{tempt-equ-x13}
\end{align}
Theorem~\ref{thm-comp} gives $d_N\leq 2\delta$. Since $k_1-k_N\geq1$ and $t_1-t_N\geq1$, equation~\eqref{tempt-equ-x13} implies $t_1-t_N=1$, $k_1-k_N=1$ and $d_N=2\delta$. Write $k_1=t_1r-u$ with $0\leq u\leq r-1$. Then, the equations $k_N=t_1r-u-1$ and $t_N=t_1-1$ imply $u=r-1$ and $k_N=t_Nr$. Thus $r\mid k_N$. Since $\mathcal{C}_N$ is optimal with $r\mid k_N$, any two distinct local protection codes for $\mathcal{C}_N$ are disjoint and of length $r+\delta-1$~\cite[Theorem 9]{Song2014Optimal}. By Theorem~\ref{Stru-x1}, $\mathcal{C}_1$ has $t_1$ local protection codes $\{C_i\}_{i=1}^{t_1}$ with $C=\cup_i^{t_1} C_i$. After truncation, these local protection codes $\{C_i\}_{i=1}^{t_1}$ can be viewed as local protection codes for $\mathcal{C}_N$, so they are disjoint and of length $r+\delta-1$. Hence $n=t_1(r+\delta-1)$. Since $k_N=n+1-d_N-(t_1-1)(\delta-1)$ and $d_N=2\delta$, we have $k_N=t_1r-\delta$. But $k_N=t_Nr=(t_1-1)r$, so $r=\delta$. Note that $r+1\geq d_N=2\delta$, hence $r+1\geq 2r$, which is impossible. Therefore $t_1=t_N$.
\end{proof}

\begin{remark}\label{rk-equality}
If $\mathcal{C}(A)$ is a nested MP code that is Hermitian(resp. Euclidean) dual-containing optimal $(r,\delta)$-LRC, then Lemma~\ref{basic-ineq} gives $r+1\geq d(\mathcal{C}(A))=d_N$, so Lemma~\ref{key-equ-x1} yields $\lceil k_1/r\rceil=\lceil k_N/r\rceil$.
\end{remark}

\begin{lemma}\label{lem-key-x1}
Let $\mathcal{C}(A)=[\mathcal{C}_1,\ldots,\mathcal{C}_{N}]\cdot A$, where $A$ is an $N\times N$ invertible matrix over $\mathbb{F}_{q^2}$ (resp. $\mathbb{F}_{q}$), assume each $\mathcal{C}_i$ is an optimal classical $(r,\delta)$-LRC, and $\mathcal{C}_1\supseteq \ldots\supseteq \mathcal{C}_{N}$. Suppose that $\mathcal{C}(A)$ is an optimal classical $(r,\delta)$-LRC that is Hermitian dual-containing (resp. Euclidean dual-containing), and let $d=d(\mathcal{C}(A))$. If the following inequality holds:
\begin{align}
(N-1)(r+1-d)-\delta+1\geq 0, \label{mix-purity-y1}
\end{align}
then $d(\mathcal{C}_1^{\perp_\mathrm{H}})>d(\mathcal{C}_{N})$ (resp. $d(\mathcal{C}_1^{\perp_\mathrm{E}})>d(\mathcal{C}_{N})$).
\end{lemma}
\begin{proof}
We show the Hermitian dual-containing case and the Euclidean dual-containing case can be proved similarly. Suppose that $\mathcal{C}_i$ has parameters $[n,k_i,d_i]_{q^2}$ for $i\in [N]$. Theorem~\ref{thm-comp} gives $d_1=\ldots=d_{N-1}=\delta$. By Theorem~\ref{Stru-x1}, $\mathcal{C}_1$ admits a decomposition $C=C_1\cup\ldots\cup C_t$ with $t=\lceil k_1/r\rceil$, where each $\mathcal{C}|_{C_i}$ is an MDS code with parameters $[n_i\leq r+\delta-1,k_i,\delta]$. Thus, we can assume that $\mathcal{C}_1$ has a parity-check matrix $H_1$ without loss of generality:
\begin{align}
H_1=
\left (
\begin{array}{cccc cccc ccc}
A_{1,1}& A_{1,2} & & && & & &&\\
& A_{2,1}&A_{2,2} &A_{2,3} && & & &&\\
& & &A_{3,1} &A_{3,2}& A_{3,3}& & & &\\
& & & & & \ddots & & & &\\
&&& && &A_{t-1,1}&A_{t-1,2}&A_{t-1,3}&\\
&&& && & & &A_{t,1}&A_{t,2}
\end{array}
\right ), \label{uni-form-z1}
\end{align}
where $M_1=(A_{1,1}, A_{1,2}),\;M_i=(A_{i,1},A_{i,2},A_{i,3})\;(2\leq i\leq t-1),\;M_t=(A_{t,1}, A_{t,2})$ generate MDS codes with same minimum distance $\delta$. We have $\rank(H_1)=n-k_1=t(\delta-1)$ due to optimality of $\mathcal{C}_1$. Since $\mathcal{C}_1\supseteq \mathcal{C}_N$, the code $\mathcal{C}_N$ has a parity-check matrix
\begin{align}
H_N=
\left (
\begin{array}{cccc cccc ccc}
A_{1,1}& A_{1,2} & & && & & &&\\
& A_{2,1}&A_{2,2} &A_{2,3} && & & &&\\
& & &A_{3,1} &A_{3,2}& A_{3,3}& & & &\\
& & & & & \ddots & & & &\\
&&& && &A_{t-1,1}&A_{t-1,2}&A_{t-1,3}&\\
&&& && & & &A_{t,1}&A_{t,2}\\
B_{1}& B_{2}&B_{3}&\cdots&\cdots&\cdots &\cdots &\cdots& B_{2t}&B_{2t+1}
\end{array}
\right ). \label{uni-form-z2}
\end{align}
where $B=(B_1,\ldots,B_{2t+1})$ has $l$ rows. Since $\mathcal{C}_N$ is optimal, we have $n-k_N=t(\delta-1)+d_N-l$. Because $\rank(H_1)=t(\delta-1)$, we obtain $l=d_N-\delta$, hence $d_N=\delta+l$.

We show that $\mathrm{wt}(\mathbf{c})>\delta+l$ for every nonzero $\mathbf{c}\in \mathcal{C}_1^{\perp_\mathrm{H}}$. Recall that $\mathcal{C}_1^{\perp_\mathrm{H}}$ is the row space of $H_1^q$, which is generated by the row sets $T_1,\ldots,T_t$, where $T_i$ consists of rows $(i-1)(\delta-1)+1$ through $i(\delta-1)$ of $H_1^q$. Let $i_0$ be the largest index such that the coefficients on $T_{i_0}$ in an expression of $\mathbf{c}$ are not all zero. The restriction of $\mathbf{c}$ to the column index of $A_{i_0,2}$ is a nonzero codeword of the MDS code generated by $A_{i_0,2}$, hence $\mathrm{wt}(\mathbf{c})\ge u_{i_0,2}-\delta+2$, where $u_{i_0,2}$ is the number of columns of $A_{i_0,2}$. It therefore suffices to prove that $u_{i_0,2}>2\delta+l-2$.

Suppose that $u_{i_0,2}\leq 2\delta+l-2$. Directly, we have $n\leq (t-1)(r+\delta-1)+(2\delta+l-2)$ in this case. Since $\mathcal{C}_1$ and $\mathcal{C}_N$ are optimal, we obtain
$$k_1=n-t(\delta-1),\qquad k_N=n-t(\delta-1)-l.$$
Thus, we have:
\begin{align}
k_1\leq (\delta-1)+(t-1)r+l,\qquad k_N\leq (\delta-1)+(t-1)r. \label{inqua-dim}
\end{align}
Theorem~\ref{thm-comp} gives following equation:
\begin{align}
\big\lceil \frac{(N-1)k_1+k_N}{r}\big\rceil=(N-1)\big\lceil \frac{k_1}{r}\big\rceil+\big\lceil\frac{k_N}{r}\big\rceil. \label{inqua-ceil-x1}
\end{align}
Let $t=\lceil k_1/r\rceil$. By Remark~\ref{rk-equality}, $t=\lceil k_N/r\rceil$, so we have
\begin{align}
\big\lceil \frac{(N-1)k_1+k_N}{r}\big\rceil=Nt. \label{equa-dim}
\end{align}
Using~\eqref{inqua-dim}, we get
$$\frac{(N-1)k_1+k_N}{r}\leq \frac{Ntr-[Nr-N(\delta-1)-(N-1)l]}{r}.$$
Since $Nr-N(\delta-1)-(N-1)l=r+[(N-1)(r+1-d)-\delta+1]$ and~\eqref{mix-purity-y1} holds, the numerator of right side of above inequality is at most $Ntr-r$, so $\lceil\frac{(N-1)k_1+k_N}{r}\rceil \leq Nt-1$, contradicting with ~\eqref{equa-dim}. Hence $u_{i_0,2}> 2\delta+l-2$.

The code generated by $A_{i_0,2}$ is MDS with parameters $[u_{i_0,2},\delta-1,u_{i_0,2}-\delta+2]$, so its minimum distance $u_{i_0,2}-\delta+2$ is larger than $\delta+l$. Since the restriction of $\mathbf{c}$ to $S_{i_0}$ is a nonzero codeword of this code, $\mathrm{wt}(\mathbf{c})>\delta+l=d_N$. Therefore, we have $d(\mathcal{C}_1^{\perp_\mathrm{H}})>d(\mathcal{C}_N)$.
\end{proof}

\begin{remark}
Similar to the Remark \ref{rk-partiy-x1}, for the general case \(C=\cup_{i=1}^t C_{i}\) where the local protection codes overlap more extensively, one can apply a completely parallel argument to the above proof. Thus, we omit the details here.
\end{remark}

Combining Lemma~\ref{lem-key-x1} with Theorem~\ref{thm-pure-xx1} yields the following corollary.

\begin{corollary}\label{coro-purity-x2}
Let $\mathcal{C}(A):=[\mathcal{C}_1,\ldots,\mathcal{C}_{N}]\cdot A$, where $A$ is an $N\times N$ invertible matrix over $\mathbb{F}_{q^2}$ (resp. $\mathbb{F}_{q}$) with odd $q$, assume each $\mathcal{C}_i$ is an optimal classical $(r,\delta)$-LRC, and $\mathcal{C}_1\supseteq \ldots\supseteq \mathcal{C}_{N}$. Let $d=d(\mathcal{C}(A))$, and suppose that $\mathcal{C}(A)$ is an optimal classical $(r,\delta)$-LRC that is Hermitian dual-containing (resp. Euclidean dual-containing). If the following inequality holds:
\begin{align}
(N-1)(r+1-d)-\delta+1\geq 0, \label{mix-purity-x1}
\end{align}
then $\mathcal{C}(A)$ induces an optimal pure quantum $(r,\delta)$-LRC. In particular, if $r\geq d+\delta-2$, then $\mathcal{C}(A)$ induces a pure quantum $(r,\delta)$-LRC.
\end{corollary}
\begin{proof}
Lemma~\ref{lem-key-x1} gives $d(\mathcal{C}_1^{\perp_\mathrm{H}})>d(\mathcal{C}_{N})$, so $\mathcal{C}(A)$ induces a pure quantum $(r,\delta)$-LRC by Theorem~\ref{thm-pure-xx1}. Since $r\geq d+\delta-2$ implies~\eqref{mix-purity-x1}, the second statement follows as well.
\end{proof}

\subsection{Third Purity Criterion: The Case $d(\mathcal{C}(A))=2\delta$}
\begin{lemma}\label{key-equ-x2}
Let $\mathcal{C}(A):=[\mathcal{C}_1,\ldots,\mathcal{C}_{N}]\cdot A$, where $A$ is an $N\times N$ invertible matrix over $\mathbb{F}_{q^2}$ (resp. $\mathbb{F}_{q}$). Suppose that each $\mathcal{C}_i$ is an optimal classical $(r,\delta)$-LRC, and $\mathcal{C}_1\supseteq \ldots\supseteq \mathcal{C}_{N}$. If $\mathcal{C}(A)$ is a Euclidean dual-containing (resp. Hermitian dual-containing) optimal $(r,\delta)$-LRC and it also satisfies:
\begin{itemize}
\item[(1)] $t=\lceil\dim(\mathcal{C}_1)/r\rceil\geq 2$;
\item[(2)] $d(\mathcal{C}(A))=\min\{D_{i}(A)d_i\mid i\in [N]\}>\delta$,
\end{itemize}
then there exists $\mathbf{c}\in \mathcal{C}(A)\backslash \mathcal{C}(A)^{\perp_{\mathrm{H}}}$ with $\mathrm{wt}(\mathbf{c})=2\delta$. In particular, $\mathrm{wt}(\mathcal{C}(A)\backslash \mathcal{C}(A)^{\perp_{\mathrm{E}}})\leq 2\delta$ (resp. $\mathrm{wt}(\mathcal{C}(A)\backslash \mathcal{C}(A)^{\perp_{\mathrm{H}}})\leq 2\delta$).
\end{lemma}
\begin{proof}
We prove the Hermitian case and the Euclidean case can be shown similarly. We now construct the desired codeword $\mathbf{c}$. Since $d(\mathcal{C}(A))>\delta$, $\mathcal{C}(A)$ belongs to Case II of Theorem~\ref{thm-comp}. Let $C_1$ be the set defined in \eqref{setC} for the code $\mathcal{C}_1$. By Theorem~\ref{Stru-x1}, $\mathcal{C}_1$ admits a decomposition $C_{1}=C_{1,1}\cup\ldots\cup C_{1,t}$. As in Theorem~\ref{non-dege-x1}, we can assume that $\mathcal{C}_1$ has a parity-check matrix $H_1$ of the form~\eqref{uni-form-z1} without loss of generality, and $\mathcal{C}_N$ has a parity-check matrix $H_N$ as in~\eqref{uni-form-z2} with $B=(B_1,\ldots,B_{2t+1})$. Let $(A^{-1})^{\dag}=(b_{i,j})_{i,j\in [N]}$. Since  $\mathcal{C}(A)^{\perp_\text{H}}=[\mathcal{C}_{\tau(1)}^{\perp_\text{H}},\ldots,\mathcal{C}_{\tau(N)}^{\perp_\text{H}}]\cdot (A^{-1})^{\dag}$ by Proposition \ref{proposition4-x1}, the parity-check matrix of $\mathcal{C}(A)$ can be given by:
\begin{align}
H=\begin{pmatrix}
b_{1,1}H_1 &b_{1,2}H_1 &\ldots & b_{1,N}H_1\\
\vdots &\vdots &\ldots & \vdots\\
b_{N-1,1}H_1 &b_{N-1,2}H_1 &\ldots & b_{N-1,N}H_1\\
b_{N,1}B &b_{N,2}B &\ldots & b_{N,N}B
\end{pmatrix}\label{qpari-tempt-x11}
\end{align}
By using the invertibility of \(A\), we conclude that $\mathcal{C}(A)$ has a parity-check matrix given by:
\begin{align}
H=\begin{pmatrix}
H_1& & &\\
& H_1& & \\
& &\ddots & \\
&& &H_{1} \\
b_{N,1}B&b_{N,2}B&\ldots &b_{N,N}B
\end{pmatrix}, \label{simp-gen-x11}
\end{align}
where the number of diagonal block matrices $H_1$ is $N$. Next, we claim that $b_{N,1}\neq0$ and $b_{N,2}\neq 0$. If $b_{N,1}=0$, then we obtain $d(\mathcal{C}(A))=\delta$ by considering the first block of $H$ given in  \eqref{simp-gen-x11}, which contradicts with $d(\mathcal{C}(A))=2\delta$. Hence, we have $b_{N,1}\neq0$. Similarly, we obtain $b_{N,2}\neq 0$. By Remark \ref{rk-equality}, \(\lceil k_1/r\rceil=\lceil k_N/r\rceil\), which implies \(\lceil \dim(\mathcal{C}(A))/r \rceil=Nt\). Since \(H\) has the form given by \eqref{simp-gen-x11}, we can find \(\lceil \dim(\mathcal{C}(A))/r \rceil=Nt\) local protection codes \(\{C_i\}_{i=1}^{Nt}\) for \(\mathcal{C}(A)\) such that \(C=\bigcup_{i=1}^{Nt} C_i\). Let $S_i=C_i\backslash (\cup_{j\neq i}^{Nt}C_j)$. Since \(\lceil \dim(\mathcal{C}(A))/r \rceil=Nt\geq 4\), we can use similar  argument to the proof of Theorem \ref{non-dege-x1} to obtain that there exists some $|S_{i_0}|\geq d_N=d(\mathcal{C}(A))$. Assume $|S_1|\geq d_N$ without loss of generality, i.e., the number of columns of \(A_{1,1}\) is at least \(d_N=d(\mathcal{C}(A))\). By applying the Decomposition Theorem \ref{Stru}, we deduce that the number of columns of \(A_{2,2}\) is at least \(\delta\). Consequently, the code \(\mathcal{E}_2\) with parity-check matrix \(A_{2,2}\) is an MDS code with minimum distance \(\delta\), and hence we can choose \(\mathbf{c}_2 \in \mathcal{E}_2\) such that \(\mathrm{wt}(\mathbf{c}_2)=\delta\). Define $\mathbf{c}_2'=(\mathbf{0}_{s_1},\mathbf{c}_2,\mathbf{0}_{l})\in\mathbb{F}^n$, where $s_1$ is the width of $(A_{1,1},A_{1,2})$ and $l=n-s_1-|\mathbf{c}_2|$. Set $\mathbf{c}=(-b_{N,2}\mathbf{c}_2',b_{N,1}\mathbf{c}_2',\mathbf{0}_v)\in\mathbb{F}^{Nn}$, where $\mathbf{0}_v$ is the zero vector of length $Nn-2n$ (and $\mathbf{c}=(-b_{N,2}\mathbf{c}_2',b_{N,1}\mathbf{c}_2')$ when $N=2$). Then, $H\mathbf{c}^\top=\mathbf{0}$ which implies $\mathbf{c}\in \mathcal{C}(A)$. Moreover, we have $\mathrm{wt}(\mathbf{c})=2\mathrm{wt}(\mathbf{c}_2')=2\delta$.

It remains to show that $\mathbf{c}\notin \mathcal{C}(A)^{\perp_{\mathrm{H}}}$. Suppose the contrary. Since the number of rows of $A_{1,1}$ is at least $d_N$, we can use similar discussion of Theorem~\ref{non-dege-x1} to show that $\mathbf{c}_2'$ belongs to the code generated by $(A_{2,1},A_{2,2},A_{2,3})$, which has minimum distance $r_2+1$. Hence $\delta=\mathrm{wt}(\mathbf{c}_2')\geq r_2+1$. Lemma~\ref{basic-ineq} gives $r_2+1\geq d(\mathcal{C}(A))$, so $\delta\geq d(\mathcal{C}(A))$, contradicting with $d(\mathcal{C}(A))>\delta$. Thus $\mathbf{c}\notin \mathcal{C}(A)^{\perp_{\mathrm{H}}}$.
\end{proof}

Applying the lemma above, we obtain the following special phenomenon for nested MP codes.

\begin{theorem}\label{thm-pure-xx12}
Let $\mathcal{C}(A):=[\mathcal{C}_1,\ldots,\mathcal{C}_{N}]\cdot A$, where $A$ is an $N\times N$ invertible matrix over $\mathbb{F}_{q^2}$ (resp. $\mathbb{F}_{q}$), suppose each $\mathcal{C}_i$ is an optimal classical $(r,\delta)$-LRC, and $\mathcal{C}_1\supseteq \ldots\supseteq \mathcal{C}_{N}$. If the following conditions hold:
\begin{itemize}
\item[(1)] $\mathcal{C}(A)$ is an optimal classical $(r,\delta)$-LRC that is Hermitian dual-containing (resp. Euclidean dual-containing);
\item[(2)] $d(\mathcal{C}(A))=2\delta$,
\end{itemize}
then $\mathcal{C}(A)$ induces an optimal pure quantum $(r,\delta)$-LRC.
\end{theorem}
\begin{proof}
If $t=\lceil k_1/r\rceil\geq2$, the we can apply Lemma~\ref{key-equ-x2} to obtain that there exists $\mathbf{c}\in \mathcal{C}(A)\backslash \mathcal{C}(A)^{\perp_{\mathrm{H}}}$ with $\mathrm{wt}(\mathbf{c})=2\delta$, so purity follows immediately.

Suppose that $t=1$ and $N=2$. Then $\mathcal{C}_1$ is an MDS code with parameters $[r_1+\delta-1,r_1,\delta]$, where $r_1\leq r$. Let $H_1$ be a parity-check matrix for $\mathcal{C}_1$. Since $\mathcal{C}_2\subseteq\mathcal{C}_1$, we can assume that $\mathcal{C}_2$ has a parity-check matrix given by:
$$H_2=\begin{pmatrix}H_1\\ B\end{pmatrix}.$$
Let $(A^{-1})^{\dag}=(b_{i,j})_{i,j\in [2]}$. Using similar discussion to the proof of Lemma~\ref{key-equ-x2}, we know that $\mathcal{C}(A)$ has a parity-check matrix given by:
$$H=\begin{pmatrix}H_1&\\&H_1\\ b_{2,1}B&b_{2,2}B\end{pmatrix}.$$
If $r_1+1>2\delta$, then we can use similar arguments to those in Theorem~\ref{non-dege-x1} and obtain a codeword with Hamming weight $2\delta$ belonging to $\mathcal{C}(A)\backslash \mathcal{C}(A)^{\perp_{\mathrm{H}}}$, hence the purity follows from this. If $r_1+1=2\delta$, then $\mathcal{C}(A)$ has parameters $[6\delta-4,3\delta-2,2\delta]$, so $\mathcal{C}(A)=\mathcal{C}(A)^{\perp_{\mathrm{H}}}$, which again gives purity.

Suppose that $t=1$ and $N\geq 3$. Then, one can use similar way to Lemma~\ref{key-equ-x2} and obtain a codeword $\mathbf{c}\in \mathcal{C}(A)\backslash \mathcal{C}(A)^{\perp_{\mathrm{H}}}$ with $\mathrm{wt}(\mathbf{c})=2\delta$, which gives purity of $\mathcal{C}(A)$.
\end{proof}

\begin{remark}\label{rk-purity-x14}
This theorem requires no inequality among \(t\), \(r\), \(\delta\), and \(d\), and hence differs from \cite[Theorem 3.2]{CaoZhou2026-imp}. Moreover, it differs from \cite[Theorem 4.3]{CaoZhou2026-imp}, which requires \(d<2\delta\).
\end{remark}

The phenomenon in Theorem~\ref{thm-pure-xx12} stems from the ``cyclic nature'' of MP codes. Not every optimal $(r,\delta)$-LRC has this property. Indeed, there exist optimal $(r,\delta)$-LRCs with $d=2\delta$ whose induced quantum codes are impure. The following example illustrates this.

\begin{example}\label{ex-opt-x1}
Let $\mathbb{F}=\mathbb{F}_{16}$ with primitive element $\alpha$ satisfying $\alpha^4+\alpha+1=0$. Define a linear code $\mathcal{C}$ over $\mathbb{F}$ with parity-check matrix
\begin{align*}
H=\begin{pmatrix}
A_1& & &\\
& A_2& & \\
& &A_3 & \\
&& &A_{4} \\
B_1&B_2&B_3 &B_{4}
\end{pmatrix},
\end{align*}
where $A_1=A_2=A_3=A_4=(1,1,1,1)$ and
\begin{align*}
B_1=\begin{pmatrix}
0 & 1 & \alpha^{5} & \alpha^{10}\\
0 & \alpha^{5} & 1 & \alpha^{10}
\end{pmatrix},
B_2=\begin{pmatrix}
0 & \alpha & \alpha^{6} & \alpha^{11}\\
0 & \alpha^{5} & 1 & \alpha^{10}
\end{pmatrix},
B_3=\begin{pmatrix}
0 & \alpha^{3} & \alpha^{8} & \alpha^{13} \\
0 & \alpha^{5} & 1 & \alpha^{10}
\end{pmatrix},
B_4=\begin{pmatrix}
0 & \alpha^{7} & \alpha^{12} & \alpha^{2} \\
0 & \alpha^{5} & 1 & \alpha^{10}
\end{pmatrix},
\end{align*}
Then $\mathcal{C}$ is a $(3,2)$-LRC. Using Magma, we know that $\mathcal{C}$ is Hermitian dual-containing, with $d(\mathcal{C})=4$ and $d(\mathcal{C}\backslash \mathcal{C}^{\perp_\text{H}})=5$. Thus $\mathcal{C}$ is an optimal $(3,2)$-LRC with parameters $[16,10,4]_{16}$ and induces an impure quantum $(3,2)$-LRC with parameters $[[16,4,5]]_{4}$.
\end{example}

\section{Impure Quantum $(r,\delta)$-LRCs Induced by Nested MP Codes}
\subsection{An Impurity Criterion for a Class of Nested MP Codes}
In this section, we determine when optimal $(r,\delta)$-LRCs from a class of nested MP codes induce impure quantum $(r,\delta)$-LRCs.

\begin{theorem}\label{thm-impure-x11}
Let $\mathcal{C}(A):=[\mathcal{C}_1,\ldots,\mathcal{C}_{N}]\cdot A$, where $A$ is an $N\times N$ invertible matrix over $\mathbb{F}_{q^2}$ (resp. $\mathbb{F}_{q}$), suppose each $\mathcal{C}_i$ is an optimal classical $(r,\delta)$-LRC, and $\mathcal{C}_1\supseteq \ldots\supseteq \mathcal{C}_{N}$. Suppose that:
\begin{itemize}
\item[(1)] $\mathcal{C}_1$ is a union of disjoint local protection codes and $\lceil\dim(\mathcal{C}_1)/r\rceil\geq2$;
\item[(2)] $\mathcal{C}(A)$ is a Euclidean dual-containing (resp. Hermitian dual-containing) optimal $(r,\delta)$-LRC;
\item[(3)] $\delta<d(\mathcal{C}(A))<2\delta$.
\end{itemize}
Then $\mathcal{C}(A)$ induces an impure quantum $(r,\delta)$-LRC if and only if $\mathcal{C}_{N}$ is Euclidean dual degenerate (resp. Hermitian dual degenerate). In this case, the induced quantum code has parameters
\begin{align}
[[Nn,2(N-1)k_1+2k_N-Nn, 2\delta]]_{q}. \label{impure-quan-z11}
\end{align}
\end{theorem}
\begin{proof}
Necessity follows from Lemma~\ref{purity-1}. For sufficiency, we treat the Euclidean dual-containing case and the Hermitian dual-containing case can be shown similarly. Assume that $\mathcal{C}_{N}$ is Euclidean dual degenerate. Condition (1) implies that $\mathcal{C}_1$ has a parity-check matrix form given by:
\begin{align}
H_1=\begin{pmatrix}
A_{1}& & & &\\
&A_{2} & & &\\
& & A_{3} & &\\
& & & \ddots& \\
&&& &A_{t}
\end{pmatrix}, \label{pari-C1-x1}
\end{align}
where $A_i$ are $(\delta-1)\times u_i$ matrices generating MDS codes with parameters $[u_i\leq r+\delta-1,\delta-1,u_i-\delta+2]$. Then $\rank(H_1)=t(\delta-1)$. Since $\mathcal{C}_1\supseteq\mathcal{C}_N$, the code $\mathcal{C}_N$ has a parity-check matrix form given by:
\begin{align}
H_N=\begin{pmatrix}
A_{1}& & & &\\
&A_{2} & & &\\
& & A_{3} & &\\
& & & \ddots& \\
&&& &A_{t}\\
B_1&B_2&\ldots& \ldots&B_{t}
\end{pmatrix}, \label{pari-C1-x2}
\end{align}
where $B_i$ has size $l\times v_i$ and $\rank(H_N)=n-k_N$. Since $\mathcal{C}_N$ is optimal, we have $n-k_N=t(\delta-1)+d_N-\delta$, so $l=d_N-\delta$.

Let $(A^{-1})^{\dag}=(b_{i,j})_{i,j\in [N]}$. As in the proof of Lemma~\ref{key-equ-x2}, $\mathcal{C}(A)$ has the parity-check matrix form given by ~\eqref{simp-gen-x11} and $b_{N,1},b_{N,2}\neq 0$. Write $u_i=r_i+\delta-1$. We claim that $u_i=d_N+\delta-2$ for all $i\in [t]$. Indeed, applying the argument of Lemma~\ref{basic-ineq} to $\mathcal{C}(A)$ gives $r_i+1\geq d_N$. If there exists some $i_1$ satisfying $r_{i_1}+1>d_N$, then the code with parity-check matrix $\begin{pmatrix}A_{i_1}\\ B_{i_1}\end{pmatrix}$ would have distance $d_N$ as in the proof of Theorem~\ref{non-dege-x1} , yielding a codeword $\mathbf{c}\in\mathcal{C}_N\backslash\mathcal{C}_N^{\perp_\mathrm{E}}$ with $\mathrm{wt}(\mathbf{c})=d_N$. This contradicts with the assumption that $\mathcal{C}_N$ is Euclidean dual degenerate. Hence $r_i+1=d_N$ for all $i$, so $u_i=d_N+\delta-2$ for $i\in [t]$.

Now take any $\mathbf{c}'\in\mathcal{C}(A)$ with $\mathrm{wt}(\mathbf{c}')=d_N$ and write $\mathbf{c}'=(\mathbf{c}_1,\ldots,\mathbf{c}_N)$. Since $H\mathbf{c}'^\top=\mathbf{0}$, we have $H_1\mathbf{c}_i^\top=\mathbf{0}$ for all $i\in[N]$, so $\mathrm{wt}(\mathbf{c}_i)\geq\delta$ whenever $\mathbf{c}_i\neq\mathbf{0}$. Because $d_N<2\delta$, exactly one $\mathbf{c}_i$ is nonzero. Hence, we can assume $\mathbf{c}_1\neq\mathbf{0}$ without loss of generality. Moreover, $b_{N,1}\neq0$, since otherwise we could find a codeword of weight $\delta$ in $\mathcal{C}(A)$, which contradicts with $d(\mathcal{C}(A))>\delta$. Thus $\mathbf{c}_1\in\mathcal{C}_N$ and $\mathrm{wt}(\mathbf{c}_1)=d_N$. Since $\mathcal{C}_N$ is dual degenerate, we obtain $\mathbf{c}_1\in\mathcal{C}_N^{\perp_\mathrm{E}}$. Writing $\mathbf{c}_1=(\mathbf{c}_{1,1},\ldots,\mathbf{c}_{1,t})$, with each $\mathbf{c}_{1,i}$ of length $u_i$, we see that there is also only one $\mathbf{c}_{1,i}\neq \mathbf{0}$ and this codeword $\mathbf{c}_{1,i}$ must belong to the code generated by $A_i$. Hence $\mathbf{c}'\in\mathcal{C}(A)^{\perp_\mathrm{E}}$. Therefore every codeword of $\mathcal{C}(A)$ with minimum Hamming weight belongs to its dual, so the induced quantum code is impure.

By Lemma~\ref{key-equ-x2}, $\mathrm{wt}(\mathcal{C}(A)\backslash\mathcal{C}(A)^{\perp_\mathrm{H}})\leq2\delta$. On the other hand, any $\mathbf{c}''=(\mathbf{c}_1'',\ldots,\mathbf{c}_N'')\in\mathcal{C}(A)\backslash\mathcal{C}(A)^{\perp_\mathrm{H}}$ must have at least two nonzero $\mathbf{c}_i'',\mathbf{c}_j''$ due to above discussion, so $\mathrm{wt}(\mathbf{c}'')\geq2\delta$. Hence the minimum distance of the induced quantum code is exactly $2\delta$, which yields the parameters given in~\eqref{impure-quan-z11}.
\end{proof}

\begin{remark}\label{rk-partiy-x15}
This theorem differs from~\cite[Theorem 4.3]{CaoZhou2026-imp} in two respects: the minimum distance of the induced quantum code is exactly $2\delta$ (rather than at least $2\delta$), and impurity is characterized through the constituent codes rather than through the length of the MP code. Note that we do not require \(\mathcal{C}_N\) to be Euclidean or Hermitian dual-containing. Hence, the above conditions also differ from those in \cite[Theorem 4.3]{CaoZhou2026-imp}.
\end{remark}

\subsection{A Construction Framework for Impure Quantum $(r,\delta)$-LRCs from Nested MP Codes}
We now use the criterion above to obtain impure quantum $(r,\delta)$-LRCs explicitly. We first introduce the following lemma.

\begin{lemma}\label{exist-cons1}
Let $q$ be an odd prime power and $p\mid N$. Then, there exists an $N\times N$ invertible matrix $A$ over $\mathbb{F}_q$ (resp. $\mathbb{F}_{q^2}$) with $D_{N-1}(A)=2$ and $AA^\top=DP_\tau$(resp. $AA^\dag=DP_\tau$) such that $\tau(N)=1$.
\end{lemma}
\begin{proof}
Define row vectors $\mathbf{a}_1=\sum_{i=1}^N \mathbf{e}_i$, $\mathbf{a}_j=\mathbf{e}_j-\mathbf{e}_N$ for $2\leq j\leq N-1$ and $\mathbf{a}_N=\mathbf{e}_N$, where $\mathbf{e}_i$ are the standard basis vectors. Let $A_1$ be the $N\times N$ matrix whose $i$th row is $\mathbf{a}_i$, where $i\in [N]$. Then $A_1$ is invertible and $D_{N-1}(A_1)=2$ due to the code generated by first $N-1$ rows has parity-check matrix given by $(1,\ldots,1)$. Now, applying Eq.~\eqref{eq-t1} or~\eqref{eq-t11} to $A_1A_1^\top$ (resp. $A_1A_1^\dag$) gives $\tau(1)=N$, hence $\tau(N)=1$ due to $\tau^2=1$. By Lemma~\ref{theorem13}, there exists a unit lower triangular matrix $L$ such that $LA_1A_1^\top L^\top=DP_\tau$ (resp. $LA_1A_1^\dag L^\dag=DP_\tau$). Let $A=LA_1$. Then $A$ is the needed matrix.
\end{proof}

Using the matrices from Lemma~\ref{exist-cons1}, the next theorem gives a computable way, via the CSS or Hermitian construction, to obtain impure quantum $(r,\delta)$-LRCs from nested MP codes. The key point is to choose appropriate constitute code $\mathcal{C}_N$.

\begin{theorem}\label{thm-impure-con}
Let $q=p^{2e}$(resp. $q=p^e$) be an odd prime power, let $\mathbb{F}=\mathbb{F}_q$, and let $r,\delta$ be positive integers with $\delta\geq2$ and $\delta< r+1<2\delta$. Let $t\geq2$ and $p\mid N$. Suppose that $\mathcal{C}_N$ has a parity-check matrix as in~\eqref{pari-C1-x2}, where
\begin{itemize}
\item[(i)] each $A_i$ is a $(\delta-1)\times (r+\delta-1)$ matrix generating an MDS code that is Euclidean self-orthogonal (resp. Hermitian self-orthogonal);
\item[(ii)] each $B_i$ is an $(r+1-\delta)\times (r+\delta-1)$ matrix such that $\begin{pmatrix}A_i\\ B_i\end{pmatrix}$ generates an MDS code;
\item[(iii)] $\langle \mathbf{u}_s, \mathbf{v}_j\rangle_\mathrm{H}=0$ (resp. $\langle \mathbf{u}_s, \mathbf{v}_j\rangle_\mathrm{E}=0$) for any row $\mathbf{u}_s$ of $A_i$ and any row $\mathbf{v}_j$ of $B_i$.
\end{itemize}
Let $\mathcal{C}_1$ be the code with parity-check matrix given by the first $t(\delta-1)$ rows of $H_N$. Take $A$ as in Lemma~\ref{exist-cons1}, and set $\mathcal{C}_i=\mathcal{C}_1$ for $i\in [N-1]$. Then $\mathcal{C}(A):=[\mathcal{C}_1,\ldots,\mathcal{C}_{N}]\cdot A$ is Hermitian dual-containing(resp. Euclidean dual-containing) and induces an impure quantum $(r,\delta)$-LRC with parameters
\begin{align}
[[Nt(r+\delta-1),(Nt-2)(r+1-\delta),  2\delta]]_{q}. \label{impure-mp-z12}
\end{align}
\end{theorem}
\begin{proof}
We treat the Hermitian dual-containing case and the Euclidean dual-containing case can be shown similarly. Condition (iii) implies that $\mathcal{C}_1^{\perp}\subseteq \mathcal{C}_N\subseteq\mathcal{C}_1$, hence $\mathcal{C}_1^{\perp}\subseteq\mathcal{C}_1$. By Lemma~\ref{coro-comp}, $\mathcal{C}(A)$ is Hermitian dual-containing. Conditions (i)--(ii) ensure that $\mathcal{C}_1$ is an optimal $(r,\delta)$-LRC with parameters $[t(r+\delta-1),tr,\delta]$ and $\mathcal{C}_N$ is an optimal $(r,\delta)$-LRC with parameters $[t(r+\delta-1),tr-l,r+1]$, where $l=r+1-\delta$. Thus, the conditions of Theorem~\ref{thm-comp} hold, which implies that $\mathcal{C}(A)$ is optimal $(r,\delta)$-LRC. Since the definition of the code $\mathcal{C}_1$, it satisfies the condition (1) of Theorem \ref{thm-impure-x11}. Next, we will show that $\mathcal{C}_N$ is dual degenerate.

Let $\mathbf{c}=(\mathbf{c}_1,\ldots,\mathbf{c}_t)\in\mathcal{C}_N$ with $\mathrm{wt}(\mathbf{c})=r+1$. Since $H_N\mathbf{c}^\top=\mathbf{0}$, we have $A_i\mathbf{c}_i^\top=\mathbf{0}$ for each $i$, so $\mathrm{wt}(\mathbf{c}_i)\geq\delta$ whenever $\mathbf{c}_i\neq\mathbf{0}$. Because $r+1<2\delta$, exactly one $\mathbf{c}_i$ is nonzero. Assume that $\mathbf{c}_1\neq\mathbf{0}$ without loss of generality. Then, the row vector $\mathbf{c}_1$ belongs to the code whose parity-check matrix given by $\begin{pmatrix}A_1\\ B_1\end{pmatrix}$, which has dimension $\delta-1$ (since any $r$ columns of $H_N$ are linearly independent). Condition (iii) implies that this code is generated by $A_1$, so $\mathbf{c}_1$ is a linear combination of the rows of $A_1$ and hence $\mathbf{c}\in\mathcal{C}_N^{\perp}$. Thus $\mathcal{C}_N$ is dual degenerate. By Theorem~\ref{thm-impure-x11}, $\mathcal{C}(A)$ induces the impure quantum code with parameters given by ~\eqref{impure-mp-z12}.
\end{proof}

\begin{remark}\label{rk-partiy-x16}
The above conditions differ from those in \cite[Corollary 4.5]{CaoZhou2026-imp}, and thus this theorem is distinct from that corollary. Moreover, because the nested structure of the MP code \(\mathcal{C}(A)\) guarantees \(\mathcal{C}(A)=\mathcal{C}(A_1)\) (here \(A_1\) is given in Lemma~\ref{exist-cons1}), this theorem provides an explicit construction through the matrix \(A_1\) given in Lemma~\ref{exist-cons1}.

Note that in \cite[Theorem 2.10]{Guruswami2026}, Guruswami, Kshirsagar, and Trivedi stated that any
$[[n,\kappa,d]]_q$ quantum code with disjoint $(r,\delta)$-recovering sets satisfies
\begin{equation}\label{eq:GKTbound}
\kappa\leq
\left(1-\frac{2(\delta-1)}{r+\delta-1}\right)n
-2\left(d-1-(\delta-1)
\left\lceil\frac{d-1}{r}\right\rceil\right).
\end{equation}
One can verify that the parameters given by \eqref{impure-mp-z12} attain this bound when \(r=\delta\). Furthermore, many such codes will be presented in Section 5.3.
\end{remark}

\subsection{Two Families of Impure Quantum $(r,\delta)$-LRCs from Nested MP Codes}
\subsubsection{A Family via the CSS Construction}
\begin{theorem}\label{impure-nest-inf1}
Let $q=p^e$ be an odd prime power, let $\mathbb{F}=\mathbb{F}_q$, and let $r\geq1$, $t,\delta\geq 2$, $p\mid N$ be positive integers satisfying:
\begin{itemize}
\item[(1)] $(r+\delta-1)\mid(q-1)$;
\item[(2)] $\delta< r+1<2\delta$.
\end{itemize}
Then there exist nested MP codes with parameters $[Nt(r+\delta-1),Ntr+\delta-r-1,r+1]_q$ that induce impure quantum $(r,\delta)$-LRC with parameters
\begin{align}
[[Nt(r+\delta-1),(Nt-2)(r+1-\delta),2\delta]]_q. \label{para-nest-x1}
\end{align}
\end{theorem}
\begin{proof}
It suffices to construct the matrix $H_N$ of~\eqref{pari-C1-x2}. Let $m=r+\delta-1$. Since $m\mid(q-1)$, we may choose a primitive $m$th root of unity $\omega\in\mathbb{F}_q$. Define $A'=(a_{i,j}')$ by $a_{i,j}'=\omega^{i(j-1)}$ for $i\in[\delta-1]$ and $j\in[m]$, and define $B'=(b_{l,j}')$ by $b_{1,j}'=1$ and $b_{l,j}'=\omega^{(\delta+l-2)(j-1)}$ for $2\leq l\leq r+1-\delta$ and $j\in[m]$. Set $A_i=A'$ and $B_i=B'$ for all $i\in [t]$. A direct check shows that conditions (i)--(iii) of Theorem~\ref{thm-impure-con} hold, which yields the desired codes.
\end{proof}

\begin{remark}\label{rk-z1}
When $2\mid N$, this recovers~\cite[Theorem 4.8]{CaoZhou2026-imp} for the case that $q$ is odd number. When $t,N,m$ are all odd, the resulting codes are new compared with that work. When \(r=\delta\) and \((2\delta-1)\mid(q-1)\), the quantum codes with parameters given by \eqref{para-nest-x1} attain the bound \eqref{eq:GKTbound}.
\end{remark}

\begin{example}\label{ex-impure-ecu1}
Let \(q=27\), \(r=\delta=7\), \(N=3\), and \(t\geq 2\). Then the hypotheses of Theorem~\ref{impure-nest-inf1} hold. We obtain nested MP codes with parameters \([39t, 21t-1, 8]_{27}\), which induce impure quantum \((7,7)\)-LRCs with parameters \([[39t, 3t-2, 14]]_{27}\) that attain the bound \eqref{eq:GKTbound}.
\end{example}

\subsubsection{A Family via the Hermitian Construction}
\begin{theorem}\label{impure-nest-inf2}
Let $q=p^{2e}$ be an odd prime power, let $\mathbb{F}=\mathbb{F}_q$, and let $r\geq1$, $t, \delta\geq2$, $p\mid N$ be positive integers satisfying:
\begin{itemize}
\item[(1)] $r+\delta-1=q$;
\item[(2)] $\delta< r+1<2\delta$.
\end{itemize}
Then there exist MP codes with parameters $[Ntq,Ntr+\delta-r-1,r+1]_{q^2}$ that induce impure quantum $(r,\delta)$-LRC with parameters
\begin{align}
[[Ntq,(Nt-2)(r+1-\delta),2\delta]]_q.  \label{para-nest-x2}
\end{align}
\end{theorem}
\begin{proof}
It suffices to construct the matrix $H_N$ of~\eqref{pari-C1-x2}. Let $\omega\in\mathbb{F}_{q^2}$ be a primitive $(q-1)$th root of unity. Define $L=(l_{u,v})$ by $l_{1,1}=1$, $l_{u,1}=0$ for $2\leq u\leq\delta-1$, and $l_{u,v}=\omega^{(u-1)(v-2)}$ for $u\in[\delta-1]$ and $2\leq v\leq q$. Define $M=(m_{s,a})$ by $m_{s,1}=0$ and $m_{s,a}=\omega^{(\delta+s-2)(a-2)}$ for $s\in[r+1-\delta]$ and $2\leq a\leq q$. Set $A_i=L$ and $B_i=M$ for all $i\in [t]$. A direct check shows that the conditions of Theorem~\ref{thm-impure-con} hold, which gives the result.
\end{proof}

\begin{remark}\label{rk-z2}
When $2\mid N$, we recover the result \cite[Theorem 4.11]{CaoZhou2026-imp} for the case that $q$ is odd number. Moreover, for odd numbers \(t, N, q\), the above impure quantum codes are not covered by \cite[Theorems 4.8 and 4.11]{CaoZhou2026-imp}. By definition, the two quantum \((r,\delta)\)-LRCs in Theorems \ref{impure-nest-inf1} and \ref{impure-nest-inf2} differ in both locality and length. Similar to Remark \ref{rk-z1}, when \(r=\delta=\frac{q+1}{2}\), the quantum codes with parameters given by \eqref{para-nest-x1} attain the bound \eqref{eq:GKTbound}.

In \cite[Theorem 10]{Galindo2026}, Galindo et al. constructed impure CSS codes from \(J\)-affine variety codes. Their codes require \(r=\delta\) and have bounded lengths. Thus, their parameters are largely distinct from those in Theorems \ref{impure-nest-inf1} and \ref{impure-nest-inf2}. A detailed comparison shows no overlap when \(N > q/2\). An overlap with \cite[Theorem 10]{Galindo2026} only occurs for the second family in Theorem \ref{impure-nest-inf2} when \(H=Nt,\; V=2\delta-1,\;a=t-1,\;h=t-\frac{1}{2}\). Except for this case, no parameter overlaps exist.

Since \cite[Theorem 5]{Rajpurohit2026} does not provide explicit minimum distances, we can only compare our exact minimum distance of quantum codes with their lower bound. Our two families have a minimum distance of \(2\delta > r+1\), which is no less than their lower bound under the same \((r,\delta)\)-locality. Furthermore, the specific code \([[12,2,5]]_{13}\) in \cite[Example 2]{Rajpurohit2026} also differs from ours, as our impure quantum codes always have \(2\delta \neq 5\).
\end{remark}

\begin{example}\label{ex-impure-ecu2}
Let \(q=9\), \(r=\delta=5\), \(N=3\), and \(t\geq 2\). Then the hypotheses of Theorem~\ref{impure-nest-inf2} hold. We obtain nested MP codes with parameters \([27t, 15t-1, 6]_{81}\), which induce impure quantum \((5,5)\)-LRCs with parameters \([[27t, 3t-2, 10]]_{9}\) that attain the bound \eqref{eq:GKTbound}.
\end{example}

\section{Concluding Remarks}\label{sec:7}
In this paper, we established a structural theorem for optimal \((r,\delta)\)-LRCs with \(d=\delta\) and used it to derive purity criteria for nested MP codes. We also obtained a necessary and sufficient condition for the impurity of a class of such codes, presented a framework for constructing impure quantum \((r,\delta)\)-LRCs from nested MP codes, and explicitly constructed two families of these codes with unbounded length.

The study in this paper also raises an interesting question for future research.
Let \(\mathcal{C}(A):=[\mathcal{C}_1,\ldots,\mathcal{C}_{N}]\cdot A\) be a nested MP code that is also an Euclidean (resp., Hermitian) dual-containing optimal $(r,\delta)$-LRC, where \(A\) is an invertible \(N\times N\) matrix. If \(d(\mathcal{C}_1^{\perp_{\mathrm{E}}})=d(\mathcal{C}_N)\) (resp., \(d(\mathcal{C}_1^{\perp_{\mathrm{H}}})=d(\mathcal{C}_N)\)) and \(\mathcal{C}_1\) cannot be expressed as a disjoint union of local protection codes, what can be said about the impurity of the quantum codes induced by \(\mathcal{C}(A)\)?

\section*{Acknowledgment}
The work of Kun Zhou was supported by the National Natural Science Foundation of China under Grant 12401040.
The work of Meng Cao was supported by the National Natural Science Foundation of China under Grant 12401684.

\end{document}